\documentclass[aps,pra,reprint,amsmath,amssymb,nofootinbib,superscriptaddress,longbibliography]{revtex4-2}
\usepackage{amsthm,mathtools,bm}
\usepackage{graphicx}
\usepackage{xcolor}
\usepackage[colorlinks=true,linkcolor=blue!45!black,citecolor=blue!45!black,urlcolor=blue!55!black]{hyperref}

\newcommand{\ii}{\mathrm{i}}
\newcommand{\dd}{\mathrm{d}}
\newcommand{\T}{\mathsf{T}}
\DeclareMathOperator{\rank}{rank}
\DeclareMathOperator{\tr}{tr}
\DeclareMathOperator{\diag}{diag}
\DeclareMathOperator{\spn}{span}
\DeclareMathOperator{\adj}{adj}
\DeclareMathOperator{\im}{Im}
\DeclareMathOperator{\re}{Re}

\theoremstyle{plain}
\newtheorem{theorem}{Theorem}

\newtheorem{lemma}{Lemma}
\theoremstyle{remark}

\begin{document}

\title{Spectral zeros and the network geometry of coupled Lindblad pseudomodes}

\author{Tatsuro Yuge}
\affiliation{Department of Physics, Shizuoka University, Shizuoka 422-8529, Japan}

% \date{\today}

\begin{abstract}
A network of coupled Lindblad pseudomodes can reproduce the influence of a Gaussian bath
on a quantum system by matching the bath correlation function.
Such networks are generally nonunique, and their geometry affects both the computational cost
of simulations and the feasibility of implementation on quantum hardware.
For rational spectral densities, we show how the zeros of the numerator govern both the freedom
in choosing the network geometry and the constraints on it.
If the numerator has $d$ complex-conjugate pairs of nonreal zeros, the networks with the
smallest number of modes, up to unitary transformations of the modes, are parametrized by a
convex set of dimension $d^2$.
Zeros at infinity, which make the spectral density decay faster than $\omega^{-2}$, set the
maximum distance between the system and the nearest dissipative site,
while real zeros preclude simultaneous damping of all modes.
If the system may couple to every site, a nearest-neighbor chain with a positive damping rate
at every site exists if and only if the spectral density is strictly positive at all real
frequencies and decays as $\omega^{-2}$ at high frequencies.
Restricting the system coupling to one end of an $n$-mode chain with site-local dissipation
imposes $n-1$ independent constraints on the bath correlation function.
These results provide criteria for selecting pseudomode networks compatible
with a given bath correlation function.
\end{abstract}

\maketitle

\section{Introduction}
\label{sec:intro}

Quantum systems coupled to structured environments often have memory effects that
invalidate the Born--Markov approximation, and many methods have been developed to
compute their dynamics without it~\cite{xu2026,keeling2026,lacroix2026}.
If the environment is Gaussian and couples linearly to the system, the reduced
dynamics is determined by the bath correlation function (BCF) alone.
Any two Gaussian environments with the same BCF are therefore interchangeable,
and one may replace a continuum of bath modes by a small set of auxiliary modes
that are themselves damped by a Lindblad equation~\cite{tamascelli2018,smirne2026}.
This is the idea behind the pseudomode method~\cite{garraway1997,pleasance2020,mascherpa2020},
and it is closely related to the hierarchical equations of motion~\cite{tanimura2020}
and to chain mappings with Markovian closures~\cite{chin2010,nusseler2022}.

The cost of such a simulation depends on the number of auxiliary modes and
on how they are connected and damped.
If the bath is discretized into undamped modes~\cite{prior2010,devega2015,woods2016},
the number of modes needed grows with the simulation time.
Independent, individually damped pseudomodes produce sums of Lorentzians and
need many modes to represent realistic spectral densities~\cite{trivedi2021}.
Fewer modes suffice if non-Lindblad forms are 
allowed~\cite{lambert2019,pleasance2020,park2024,thoenniss2025}, but the evolution including
the auxiliary modes is then not guaranteed to be completely positive.
Modes that interact and share dissipators have also been used within the Lindblad
form~\cite{dorda2014,dorda2015,dorda2017,mascherpa2020,lednev2024}.
In Ref.~\cite{huang2026} this approach was formulated as
\emph{coupled Lindblad pseudomodes}, in which fewer modes suffice.
It was then proved in Ref.~\cite{mullerstrunz2026} that any BCF that is a sum
of $N$ exponentials with a non-negative spectral density is reproduced exactly
by $N$ coupled modes, only one of which needs to be damped.

Coupling the modes also makes the representation generally nonunique:
a given BCF can be produced by infinitely many networks of auxiliary modes,
which differ in which modes couple with the system, which modes are damped,
and which modes interact with each other.
These differences matter in practice.
The cost of tensor-network simulations depends on the geometry of the
network~\cite{dorda2017,somoza2019,lacroix2026}.
Coupled Lindblad pseudomodes have also been used in quantum
circuits~\cite{cainelli2026,ye2026}, whose cost depends on whether the coupling between
the modes is placed in the Hamiltonian or in the dissipator.
Analog quantum simulators typically offer only local dissipation,
and fitting procedures often impose a structure from the outset,
such as a nearest-neighbor chain with a positive damping rate on every
site~\cite{mascherpa2020}, without knowing which BCFs that structure excludes.
In Ref.~\cite{mullerstrunz2026}, several freedoms in the choice of the network were listed and
their systematic use was left as an open problem;
it was also shown there that, in general, the damped mode cannot be decoupled from the
system, so that a chain damped only at the mode farthest from the system cannot be
obtained.
In Ref.~\cite{alford2026}, for two modes with a symmetric spectral
density, the possibility of damping all modes was related to the positivity of the spectral density,
and the general case was left open.
We therefore ask where the coupling to the system and the dissipation can be placed
among all networks that produce a given BCF.

\begin{figure}[tb]
\includegraphics[width=\columnwidth]{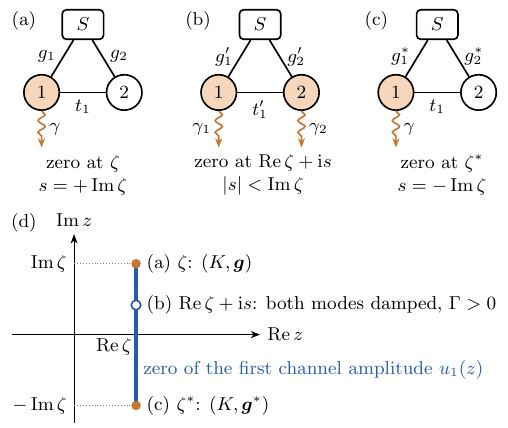}
\caption{Equivalent two-mode realizations of a bath correlation function $C(t)$.
(a)~The chain of Eq.~\eqref{eq:twomode}: the system $S$ couples to both modes with
amplitudes $(g_1,g_2)$, and only mode~1 is damped (one jump operator with rate $\gamma$).
(b)~A realization in which both modes are damped (two jump operators with rates $\gamma_1$ and $\gamma_2$),
shown in the eigenbasis of $\Gamma$, with couplings $g_1'$, $g_2'$, and $t_1'$ that differ
from those in (a).
(c)~The chain of (a) with couplings $(g_1^*,g_2^*)$.
All three give the same $C(t)$, but (a) and (c) are not related by a unitary
transformation of the modes.
(d)~The realizations form a segment, parametrized by the position
$\re\zeta+\ii s$ ($-|\im\zeta|\leq s\leq|\im\zeta|$) of the zero of the first
channel amplitude $u_1(z)$ in the decomposition~\eqref{eq:twomodefamily}, where
$\zeta=\epsilon_2-t_1g_2/g_1$ is the transmission zero of (a).
The end points (filled circles) are the single-jump realizations (a) and (c); the
interior points, such as (b) (open circle), have $\Gamma>0$. The figure is drawn for
$\im\zeta>0$.}
\label{fig:twomode}
\end{figure}

Figure~\ref{fig:twomode} illustrates the question with two modes.
A chain in which one mode is damped and the system couples to both modes with
complex amplitudes $(g_1,g_2)$ such that $\im(g_2/g_1)\neq0$ has the same BCF as
the same chain with amplitudes $(g_1^*,g_2^*)$,
although these are not related by a unitary transformation of the modes.
Between them lies a one-parameter family of networks in which both modes are damped.
The purpose of this paper is to explain this picture and to extend it to any number of modes.

Our answer has three steps, each of which is summarized in one theorem.

First, we identify the freedom that remains when the BCF is fixed.
Every Lindblad jump operator is a channel through which excitations injected by
the system leave the network, and the spectral density is the sum of the emission
spectra into these channels.
Each emission spectrum is a rational function of $\omega$ with the same denominator,
which is fixed by the BCF. 
The numerator of the spectral density is a single non-negative polynomial $\Pi(\omega)$,
which we call the \emph{spectral polynomial}.
We show that the network realizations with the smallest number of modes that produce 
a given BCF are in one-to-one correspondence,
up to a unitary transformation of the modes, with the ways of decomposing
$\Pi(\omega)$ into a sum of squared moduli of polynomials, one for each channel
(Theorem~\ref{thm:real}).
These decompositions are parametrized by a convex set,
and its size is set by the zeros of $\Pi(z)$ off the real axis:
with $d$ pairs of complex-conjugate zeros it has dimension $d^2$,
and a realization needs at most $d+1$ jump operators.
Theorem~\ref{thm:real} uses a combination of some results in control theory~\cite{willems1971,ferrante1999} 
and algebraic geometry~\cite{chua2017}, and translates them into pseudomode
variables, where they place previous constructions~\cite{mullerstrunz2026,huang2026} in one framework.

Second, we show that the placement of the dissipation is constrained by the other
zeros of $\Pi(z)$ (Theorem~\ref{thm:place}).
Zeros at infinity appear as a fast-decaying spectral tail and fix the distance
between the system and the nearest dissipation: if the spectral density decays as
$\omega^{-2(k+1)}$, the first $k$ sites of the chain seen by the system are lossless
in every minimal realization.
Real zeros are frequencies at which the spectral density vanishes, i.e., at which
the network cannot emit at all; they forbid damping all modes.
A frequency at which the spectral density vanishes by interference between emission
paths, as in the Fano effect in cavity QED~\cite{kobayashi2026}, is an example of such a
zero.
If there are neither zeros at infinity nor real zeros, a nearest-neighbor chain with a positive damping rate on
every site exists.

Third, we consider networks in which both the coupling and the dissipation are local.
A chain coupled to the system at one end and carrying only site-local dissipation
is determined uniquely by the BCF, and such chains realize only a family of
codimension $n-1$ among all BCFs with $n$ modes (Theorem~\ref{thm:endchain}).
If only a single site is damped, $\Pi(z)$ has only real zeros and zeros at infinity,
and we characterize the BCFs that are realized in this way.

This paper is organized as follows.
Section~\ref{sec:setup} defines coupled Lindblad pseudomodes and shows the
nonuniqueness in the two-mode example.
Section~\ref{sec:real} identifies the freedom and describes the realization space
(Theorem~\ref{thm:real}).
Section~\ref{sec:place} shows how the zeros of $\Pi(z)$ constrain the placement of
dissipation (Theorem~\ref{thm:place}), and Sec.~\ref{sec:endchain} treats chains
with local coupling and local dissipation (Theorem~\ref{thm:endchain}).
Section~\ref{sec:numerics} gives numerical examples, and
Sec.~\ref{sec:discussion} summarizes the results and discusses their implications.
Proofs are collected in the Appendices.

\section{Setup}
\label{sec:setup}

\subsection{Coupled Lindblad pseudomodes}
\label{sec:setup-pm}

Consider a system with Hamiltonian $\hat H_{\mathrm S}$ coupled to a bosonic bath,
where the total Hamiltonian is given by $\hat H_{\mathrm{tot}}=\hat H_{\mathrm S}+\hat S \hat B+\hat H_{\mathrm B}$.
Here, $\hat S$ is a Hermitian system operator,
$\hat H_{\mathrm B}$ is the bath Hamiltonian, which is quadratic in the bath modes,
and $\hat B$ is a Hermitian bath operator linear in them.
The system and the bath are initially in a product state
$\hat\rho_{\mathrm S}(0)\otimes\hat\rho_{\mathrm B}$, where $\hat\rho_{\mathrm B}$ is a
stationary Gaussian state with $\tr(\hat B\hat\rho_{\mathrm B})=0$, for example a Gibbs
state at temperature $T$. The reduced dynamics of the system is then determined by
the bath correlation function
\begin{equation}
  C_{\mathrm{bath}}(t)=\tr\bigl[\hat B(t)\hat B(0)\hat\rho_{\mathrm B}\bigr],
  \label{eq:Cbath}
\end{equation}
where $\hat B(t)=e^{\ii\hat H_{\mathrm B}t}\hat Be^{-\ii\hat H_{\mathrm B}t}$.
Since $\hat B$ is Hermitian and $\hat\rho_{\mathrm B}$ is stationary,
$C_{\mathrm{bath}}(-t)=C_{\mathrm{bath}}(t)^*$. With a single coupling operator, all
functions below are scalar. 
In the coupled Lindblad pseudomode method~\cite{huang2026} the bath is replaced by
$n$ auxiliary bosonic modes $\hat{\bm a}=(\hat a_1,\dots,\hat a_n)^\T$, initially in the vacuum.
The state $\hat\rho(t)$ of system and modes obeys
\begin{align}
  \frac{\dd\hat\rho(t)}{\dd t}
  &=-\ii\bigl[\hat H_{\mathrm S}+\hat S(\bm g^\dagger\hat{\bm a}+\hat{\bm a}^\dagger \bm g)+\hat{\bm a}^\dagger H\hat{\bm a},\,\hat\rho(t)\bigr]
  \notag\\
  &\quad+\sum_\mu\Bigl(\hat L_\mu\hat\rho(t)\hat L_\mu^\dagger
     -\frac{1}{2}\bigl\{\hat L_\mu^\dagger \hat L_\mu,\hat\rho(t)\bigr\}\Bigr),
  \label{eq:lindblad}
\end{align}
where $H$ is an $n\times n$ Hermitian matrix describing the frequencies and mutual
couplings of the modes, $\bm g\in\mathbb C^n$ contains the couplings to the system, and
$\hat L_\mu=\bm\ell_\mu^\dagger\hat{\bm a}$ with $\bm\ell_\mu\in\mathbb C^n$ are linear jump operators.
In the absence of coupling to the system,
the mode amplitudes obey $\dd\hat{\bm a}(t)/\dd t=-\ii K\hat{\bm a}(t)+(\text{noise})$ with
\begin{equation}
  K=H-\ii\Gamma,\qquad
  \Gamma=\frac{1}{2}\sum_\mu\bm\ell_\mu\bm\ell_\mu^\dagger\ \geq 0 .
  \label{eq:K}
\end{equation}
The modes play the role of the bath through
$\hat B_{\mathrm{aux}}=\bm g^\dagger\hat{\bm a}+\hat{\bm a}^\dagger \bm g$, and the
counterpart of Eq.~\eqref{eq:Cbath} is the correlation function of
$\hat B_{\mathrm{aux}}$ in the vacuum $\hat\rho_{\mathrm{vac}}$ of the modes, in which
the Heisenberg evolution is replaced by the Lindblad evolution of the modes alone,
generated by the second line of Eq.~\eqref{eq:lindblad} together with
$\hat{\bm a}^\dagger H\hat{\bm a}$:
\begin{align}
  C(t)&=\tr\bigl[\hat B_{\mathrm{aux}}\,e^{\mathcal L_{\mathrm{aux}}t}
  \bigl(\hat B_{\mathrm{aux}}\hat\rho_{\mathrm{vac}}\bigr)\bigr]\notag\\
  &=\bm g^\dagger e^{-\ii Kt}\bm g\qquad(t\geq 0).
  \label{eq:bcf}
\end{align}
The second equality holds because $\hat B_{\mathrm{aux}}\hat\rho_{\mathrm{vac}}
=\hat{\bm a}^\dagger\bm g\,\hat\rho_{\mathrm{vac}}$ contains a single excitation, whose
amplitude evolves as $e^{-\ii Kt}\bm g$.
For $t<0$, $C(t)$ is defined by $C(-t)=C(t)^*$.
If $C(t)=C_{\mathrm{bath}}(t)$, the reduced dynamics of the system is the same as
with the original bath~\cite{tamascelli2018,tamascelli2019}.
In practice, $(K,\bm g)$ is determined by fitting $C(t)$ to $C_{\mathrm{bath}}(t)$.
In this paper we take the fitted $C(t)$ as given and ask by which realizations
it can be represented; the BCF, $F(z)$, $\tilde C(\omega)$, and $\Pi(\omega)$ below
refer to $C(t)$.
We call the triple $(H,\Gamma,\bm g)$, or equivalently the pair $(K,\bm g)$, a
\emph{physical realization} of $C(t)$.
The matrix $\Gamma$ determines the jump operators up to a unitary mixing of the
channels, and $\rank\Gamma$ is the minimal number of jump operators.
In a given basis of modes, the nonzero entries of $\bm g$, $\Gamma$, and $H$ tell
which modes couple to the system, which are damped, and which interact.

In the frequency domain we use the resolvent function
\begin{equation}
  F(z)=\bm g^\dagger R(z)\bm g,\qquad R(z)=(K-zI)^{-1}.
  \label{eq:F}
\end{equation}
The spectral density
$\tilde C(\omega)=\int_{-\infty}^{\infty}e^{\ii\omega t}C(t)\,\dd t$ is
$\tilde C(\omega)=2\im F(\omega+\ii0)$, and the identity
$R(z)-R(z)^\dagger=2\ii R(z)^\dagger(\Gamma+\im z\,I)R(z)$ gives
\begin{equation}
  \im F(z)=\bm g^\dagger R(z)^\dagger\bigl(\Gamma+\im z\,I\bigr)R(z)\bm g .
  \label{eq:imF}
\end{equation}
The function $F(z)$ is rational, because the entries of $R(z)$ are rational
functions of $z$ with the denominator $\det(K-zI)$. Its poles are among the
eigenvalues of $K$, which lie in the closed lower half plane, because
$K\bm x=\lambda\bm x$ implies $\im\lambda\,\|\bm x\|^2=-\bm x^\dagger\Gamma\bm x\leq 0$.
By Eq.~\eqref{eq:imF}, moreover, $\im F(z)\geq 0$ in the upper half plane, so that
$F(z)$ is a rational Herglotz function. It is strictly proper, i.e., $F(z)\to 0$
as $z\to\infty$ (the degree of its numerator is smaller than that of its
denominator); more precisely, $F(z)=-\|\bm g\|^2/z+O(z^{-2})$, where
$\|\bm g\|^2=C(0)=(2\pi)^{-1}\int\tilde C(\omega)\,\dd\omega$ is the total weight of
the spectral density.
The \emph{degree} of $F(z)$ is its number of poles counted with multiplicity
(the McMillan degree~\cite{brockett1970}).
A physical realization is \emph{minimal} if its number of modes $n$ equals the
degree of $F(z)$; equivalently, both $\{K^j\bm g\}_{j=0}^{n-1}$ and
$\{(K^\dagger)^j\bm g\}_{j=0}^{n-1}$ span $\mathbb C^n$.
We call $F(z)$ \emph{stable} if all its poles lie in the open lower half plane.

Two facts about $F(z)$ are known (see Appendix~\ref{app:setup} for the proof).
(i) Every strictly proper rational function $F(z)\not\equiv 0$ that is analytic
with $\im F(z)\geq 0$ in the upper half plane has a physical realization, and the
minimal number of modes equals its degree. This is the positive-real
lemma~\cite{anderson1967,alpay2011} written in pseudomode variables; for stable
functions with distinct poles it was shown constructively in Ref.~\cite{mullerstrunz2026}.
(ii) Poles on the real axis are simple, and
\begin{equation}
  F(z)=F_{\mathrm{st}}(z)+\sum_{j=1}^p\frac{w_j}{\omega_j-z}
  \label{eq:foster}
\end{equation}
with distinct real $\omega_j$, $w_j>0$, and a stable rational Herglotz function
$F_{\mathrm{st}}(z)$, which has the nonreal poles of $F(z)$ with
their multiplicities. Every minimal realization of $F(z)$ is unitarily equivalent
to the direct sum of a minimal realization
of $F_{\mathrm{st}}(z)$ and $p$ undamped modes, with $H=\diag(\omega_1,\dots,\omega_p)$,
$\bm g=(\sqrt{w_1},\dots,\sqrt{w_p})^\T$ and $\Gamma=0$.
Thus the real poles, which give delta peaks $2\pi w_j\,\delta(\omega-\omega_j)$ in
the spectral density, belong to undamped modes that are decoupled from the rest
of the network. These modes can be split off, and in the rest of this paper we assume that $F(z)$ is
stable.
The poles of $F(z)$ may coincide. A diagonalizable $K$ gives only simple poles, so
that $K$ is not diagonalizable in a minimal realization when $F(z)$ has a multiple
pole; the two-mode chain with a squared-Lorentzian spectrum~\cite{alford2026} is an
example.

Finally, we summarize the notation.
Throughout, $\omega$ denotes a real frequency and $z$ a complex one.
A polynomial or rational function introduced on the real axis, such as
$\Pi(\omega)$ below, is identified with its continuation to the complex plane,
written with the argument $z$; its zeros and poles refer to this continuation.
A polynomial is called \emph{monic} if the coefficient of its highest power is $1$;
it is then determined by its zeros, counted with multiplicity.
For a rational function $\varphi(z)$, the
function $\varphi(z^*)^*$ is again a rational function of $z$, with
complex-conjugated coefficients; its poles are the complex conjugates of those of
$\varphi(z)$, and it equals $\varphi(\omega)^*$ on the real axis.
For Hermitian matrices $A$ and $B$, $A\leq B$ ($A<B$) means that $B-A$ is positive
semidefinite (positive definite).

\subsection{Nonuniqueness: a two-mode example}
\label{sec:setup-ex}

If $(K,\bm g)$ is a physical realization and $U$ is unitary, then
$(UKU^\dagger,U\bm g)$ is also a physical realization of the same $C(t)$.
This is a unitary transformation $\hat{\bm a}\mapsto U\hat{\bm a}$ of the modes, i.e., a
change of the basis of modes; it changes the form of $H$,
$\Gamma$ and $\bm g$, but not the number of jump operators.
There is a second, less obvious freedom.
Consider a minimal two-mode realization with
\begin{equation}
  K=\begin{pmatrix}\epsilon_1-\ii\gamma&t_1\\ t_1&\epsilon_2\end{pmatrix},\qquad
  \bm g=\begin{pmatrix}g_1\\ g_2\end{pmatrix},
  \label{eq:twomode}
\end{equation}
with $t_1>0$ and $\gamma>0$: mode 1 is damped, mode 2 is not, and the system couples
to both. A direct calculation of Eq.~\eqref{eq:F} gives
\begin{equation}
  F(z)=\frac{(\epsilon_2-z)|g_1|^2+(\epsilon_1-\ii\gamma-z)|g_2|^2
  -2t_1\re(g_1^*g_2)}{D(z)} ,
  \label{eq:twomodeF}
\end{equation}
with $D(z)=(z-\epsilon_1+\ii\gamma)(z-\epsilon_2)-t_1^2$.
The function $F(z)$ depends on the relative phase $\theta$ of $g_1$ and $g_2$ only
through $\cos\theta$. Thus $(K,\bm g)$ and $(K,\bm g^*)$ give the same BCF; this reflects
that $K^\T=K$ in this basis. The property $K^\T=K$ depends on the basis of modes,
but any single-jump realization takes this form in a suitable basis
(Sec.~\ref{sec:structure}).
We will see that for $\sin\theta\neq 0$ these two realizations are not related by a
unitary transformation of the modes, and that they are the end points of a
continuous family of realizations with two jump operators
(Sec.~\ref{sec:thm1}). The same example will also illustrate the
constraints of Secs.~\ref{sec:place} and \ref{sec:endchain}.
The next section explains where this freedom comes from.

\section{Realization space}
\label{sec:real}

\subsection{Emission spectrum and its channel decomposition}
\label{sec:channels}

For real $\omega$, Eqs.~\eqref{eq:K} and \eqref{eq:imF} give
\begin{equation}
  \im F(\omega)=\frac12\sum_\mu\bigl|\bm\ell_\mu^\dagger R(\omega)\bm g\bigr|^2 .
  \label{eq:emission}
\end{equation}
This has a simple interpretation.
The vector $R(\omega)\bm g$ is the response of the mode amplitudes when the system
drives the network at frequency $\omega$, and
$|\bm\ell_\mu^\dagger R(\omega)\bm g|^2$ is the rate at which the driven network emits into
the channel of the jump operator $\hat L_\mu$.
The spectral density is the total emission spectrum, and each realization splits it
into contributions of its channels.
Two realizations of the same $C(t)$ must have the same sum in
Eq.~\eqref{eq:emission}, but they may split it differently.

To compare the splittings of different realizations, we clear the denominators
in Eq.~\eqref{eq:emission}.
Let $D(z)=\det(zI-K)$, and let $\adj A$ denote the adjugate of a matrix $A$ (the
transposed matrix of cofactors), so that $A\adj A=(\det A)\,I$.
Since $R(z)=(K-zI)^{-1}=-\adj(zI-K)/D(z)$, every entry of $R(\omega)$ is a
polynomial divided by $D(\omega)$, and every term of Eq.~\eqref{eq:emission} has the
common denominator $|D(\omega)|^2$. The vector $D(z)R(z)\bm g=-\adj(zI-K)\,\bm g$ has
polynomial entries of degree at most $n-1$, and we write
\begin{equation}
  D(z)\,R(z)\bm g=W\,\bm m(z),
  \label{eq:W}
\end{equation}
with $\bm m(z)=(1,z,\dots,z^{n-1})^\T$ and a constant $n\times n$ matrix $W$, which is invertible for a minimal
realization (see Appendix~\ref{app:invW} for the proof of invertibility).
Define the \emph{channel amplitudes}
\begin{equation}
  u_\mu(\omega)=\frac{1}{\sqrt2}\,D(\omega)\,\bm\ell_\mu^\dagger R(\omega)\bm g
  =\frac{1}{\sqrt2}\,\bm\ell_\mu^\dagger W\,\bm m(\omega),
  \label{eq:channel}
\end{equation}
which are polynomials of degree at most $n-1$, and the
\emph{spectral polynomial}
\begin{equation}
  \Pi(\omega)=|D(\omega)|^2\,\im F(\omega)=\sum_\mu|u_\mu(\omega)|^2 .
  \label{eq:Pi}
\end{equation}
$\Pi(\omega)$ is a real, non-negative polynomial of degree at most $2n-2$ 
and is the numerator of
the spectral density: $\tilde C(\omega)=2\Pi(\omega)/|D(\omega)|^2$.

$\Pi(\omega)$ is the same for all minimal realizations of $F(z)$ since so is $D(z)$.
To see this, write $F(z)=-N(z)/D(z)$ with $N(z)=\bm g^\dagger\adj(zI-K)\,\bm g$.
The poles of $F(z)$ are among the zeros of $D(z)$, but a common zero of $N(z)$ and
$D(z)$ would cancel and not be a pole.
In a minimal realization no cancellation occurs, because $F(z)$ has degree
$n=\deg D$. Hence $D(z)$ is the monic polynomial whose zeros are the poles of
$F(z)$, counted with multiplicity, and it is the same for all minimal realizations.
We note that a nonminimal realization can have cancellations.
In the following, $D(z)$ and $\Pi(\omega)$ always refer to minimal realizations.

We call a representation of $\Pi(\omega)$ as a sum of squared moduli of polynomials
of degree at most $n-1$, as in Eq.~\eqref{eq:Pi}, a
\emph{channel decomposition} of $\Pi(\omega)$, and we identify decompositions that
differ by a unitary mixing of the channels.
Writing $u_\mu(\omega)=\sum_ju_{\mu j}\omega^j$, a channel decomposition defines the
positive semidefinite Hermitian matrix $G$ with $G_{jk}=\sum_\mu u_{\mu j}^*u_{\mu k}$,
which satisfies
\begin{equation}
  \Pi(\omega)=\bm m(\omega)^\dagger G\,\bm m(\omega)\qquad(\omega\in\mathbb R).
  \label{eq:gram}
\end{equation}
Conversely, any positive semidefinite $G$ satisfying Eq.~\eqref{eq:gram} defines a
channel decomposition, by writing $G$ as a sum of rank-one matrices; the number of
terms needed is $\rank G$. We call $G$ the \emph{channel matrix}.
The decomposition of $G$ into rank-one terms is not unique, but any two of them are
related by a unitary matrix that mixes the channels, after channels with zero
amplitude have been added to make the numbers of terms equal. Channel decompositions, up to unitary mixing of
the channels and channels with zero amplitude, and channel matrices are thus in
one-to-one correspondence. By Eq.~\eqref{eq:channel}, the channel matrix of a
realization $(H,\Gamma,\bm g)$ is $G=W^\dagger\Gamma W$.

We label the rows and columns of $G$ from $0$ to $n-1$, like the entries of
$\bm m(z)$. Writing $\Pi(\omega)=\sum_{l=0}^{2n-2}\pi_l\omega^l$, Eq.~\eqref{eq:gram} is the set of
$2n-1$ real linear conditions
\begin{equation}
  \sum_{j+k=l}G_{jk}=\pi_l\qquad(l=0,1,\dots,2n-2),
  \label{eq:antidiag}
\end{equation}
where the sum runs over the pairs $(j,k)$ with $0\leq j,k\leq n-1$ and $j+k=l$.
For $n=2$, for instance, they read $G_{00}=\pi_0$, $2\re G_{01}=\pi_1$, and
$G_{11}=\pi_2$.
We denote by $\mathcal G(\Pi)$ the set of all channel matrices, i.e., of all
$G\geq 0$ satisfying Eq.~\eqref{eq:antidiag}, and call it the
\emph{realization space}: by Theorem~\ref{thm:real} below, its points label the
minimal realizations up to a unitary transformation of the modes.
It is convex: any mixture (weighted average) of two channel matrices is again a channel
matrix, because emission spectra add.
An extreme point of a convex set is a point that is not the midpoint of two
distinct points of the set; an extreme point of $\mathcal G(\Pi)$ is thus a channel
matrix that is not a mixture of two others.
In real algebraic geometry, the set of positive semidefinite Gram matrices of a
non-negative polynomial is called its Gram spectrahedron~\cite{chua2017}; it
parametrizes the representations of the polynomial as a sum of squares of real
polynomials. $\mathcal G(\Pi)$ is its Hermitian
counterpart~\cite{chua2017,mayer2021}, for sums of squared
moduli of complex polynomials.

\subsection{The realization space}
\label{sec:thm1}

The dimension of $\mathcal G(\Pi)$ is set by the zeros of $\Pi(z)$.
Let the degree of $\Pi(z)$ be $2(n-1-k)$. Compared with the largest possible
degree $2n-2$, $k$ pairs of zeros are missing; we regard them as zeros at
infinity, since a pair of zeros of $\Pi(z)$ that moves to infinity lowers the
degree by two. That is, we regard $\Pi(z)$ as a polynomial of formal degree $2n-2$, and
$w^{2n-2}\,\Pi(1/w)$ has a zero of order $2k$ at $w=0$. The spectral density itself, as a
rational function, has a zero of order $2(k+1)$ at infinity, which is present even for
$k=0$; that is, it decays as $\omega^{-2(k+1)}$ for $\omega\to\pm\infty$. We call $k$ the
\emph{tail degree}. Let the real zeros have
total multiplicity $2r$ (they have even multiplicity because
$\Pi(\omega)\geq 0$). Put
\begin{equation}
  d=n-1-k-r ,
  \label{eq:d}
\end{equation}
the number of pairs of complex-conjugate zeros, counted with multiplicity.

The following theorem describes the realization space (see Appendix~\ref{app:real} for the
proof).

\begin{theorem}
\label{thm:real}
Let $F(z)$ be stable of degree $n$.
\begin{enumerate}
\item[(a)] The minimal physical realizations of $F(z)$, taken up to a unitary
  transformation of the modes, are in one-to-one correspondence with the channel
  decompositions of the spectral polynomial $\Pi(\omega)$, i.e., with the points of
  $\mathcal G(\Pi)$.
  The number of independent jump operators of a realization equals the smallest number of
  terms in its channel decomposition, $\rank\Gamma=\rank G$.
\item[(b)] The dimension of $\mathcal G(\Pi)$ is $d^2$.
  In any channel decomposition, every amplitude has degree at most $n-1-k$, and
  each real zero of $\Pi(z)$ is a zero of every amplitude with at least half its
  multiplicity.
  Every minimal realization has $\rank\Gamma\leq d+1$, with equality if and only
  if its channel matrix does not lie on the relative boundary of $\mathcal G(\Pi)$,
  i.e., its boundary as a set of dimension $d^2$.
\item[(c)] The single-jump realizations are in one-to-one correspondence with the
  factorizations $\Pi(\omega)=|u(\omega)|^2$, up to a constant phase of $u(z)$.
  Their number is at most $2^d$,
  with equality if and only if the nonreal zeros are simple, and they are extreme points of
  $\mathcal G(\Pi)$. For $d=1$ they are the only extreme points. 
  For every $d\geq2$ there are also extreme points of rank 2, so that $\mathcal G(\Pi)$ is
  not the convex hull of the single-jump realizations.
\end{enumerate}
\end{theorem}

The proof uses an explicit form of the correspondence in Theorem~\ref{thm:real}(a),
given by the solutions of the positive-real lemma.
We state this form here, because it is also used below for the
extremal realizations and in the numerical examples. 
Fix one minimal realization $(K,\bm g)$ as a reference, with $W$ as in Eq.~\eqref{eq:W}.
Then, any minimal realization is $(XKX^{-1},X\bm g)$ for a unique invertible matrix $X$,
and $P=X^\dagger X$ satisfies
\begin{equation}
  P>0,\quad P\bm g=\bm g,\quad
  Q(P)\equiv\frac{\ii}{2}\bigl(PK-K^\dagger P\bigr)\geq 0 .
  \label{eq:kyp}
\end{equation}
Conversely, any $P$ satisfying Eq.~\eqref{eq:kyp} and any unitary matrix $U$ give a
realization $(XKX^{-1},X\bm g)$ through $X=UP^{1/2}$; its dissipation matrix is
$\Gamma'=(X^{-1})^{\dagger}Q(P)X^{-1}$, and its channel matrix is
\begin{equation}
  G(P)=W^\dagger Q(P)\,W .
  \label{eq:GP}
\end{equation}
The map $P\mapsto G(P)$ is a bijection from the set of matrices $P$
that satisfy Eq.~\eqref{eq:kyp} onto $\mathcal G(\Pi)$.
Equation~\eqref{eq:kyp} is the positive-real lemma~\cite{anderson1967,alpay2011},
and $P$ is the inverse of the stationary covariance of the auxiliary Ornstein--Uhlenbeck process of
Ref.~\cite{mullerstrunz2026} if their representation with diagonal $K$, which is
not itself a physical realization, is taken as the reference (see Sec.~\ref{sec:previous}).
The correspondence between such $P$ and spectral
factors that differ by more than a unitary is known in control
theory~\cite{willems1971,ferrante1999}; Theorem~\ref{thm:real}(a) states it in
pseudomode variables, where a spectral factor is a channel decomposition.

The matrix $P$ depends on the reference realization: if the reference is replaced by 
$(YKY^{-1},Y\bm g)$, the same realization is
described by $(Y^{-1})^{\dagger}PY^{-1}$. Its channel matrix $G(P)$, in contrast, is
independent of the reference, and the set $\mathcal G(\Pi)$ over which it ranges is
determined by the BCF alone.

If $\Pi(z)$ has no real zeros and full degree $2n-2$, i.e., $k=r=0$ and $d=n-1$,
the dimension $d^2=(n-1)^2$ in Theorem~\ref{thm:real}(b) is a count of parameters: an $n\times n$
Hermitian matrix $G$ has $n^2$ real parameters, and Eq.~\eqref{eq:antidiag} imposes
$2n-1$ conditions.

If $\Pi(z)$ has no nonreal zeros, i.e., $d=0$,
Theorem~\ref{thm:real}(b) shows that
$\mathcal G(\Pi)$ is a single point and $\rank\Gamma=1$: the minimal realization is unique up
to a unitary transformation of the modes, and it has a single jump operator.

We also note that  $\mathcal G(\Pi)$ is bounded and closed: since $G\geq0$ and the value of
$\bm m(\omega)^\dagger G\,\bm m(\omega)$ is fixed for every $\omega$, the entries of $G$ are
bounded, and all conditions are equalities or nonstrict inequalities.
Hence quantities that depend continuously on the realization,
such as the ratio $\lambda_{\min}(\Gamma)/\tr\Gamma$ of the smallest eigenvalue
$\lambda_{\min}(\Gamma)$ of $\Gamma$ to its trace, attain their maxima on $\mathcal G(\Pi)$.
Quantities that are constant on the realization space include the poles,
$\|\bm g\|^2=C(0)$, and $\tr\Gamma=-\im\tr K$, the sum of the decay rates of the
poles: the total damping is the same in all realizations, and only its distribution
over the modes can be chosen.

We illustrate Theorem~\ref{thm:real} with the two-mode example.
For the chain~\eqref{eq:twomode} the only jump operator acts on mode 1, and
\begin{equation}
  \Pi(\omega)=\gamma\,|g_1|^2\,|\omega-\zeta|^2,\qquad
  \zeta=\epsilon_2-t_1\,\frac{g_2}{g_1} .
  \label{eq:twomodePi}
\end{equation}
The zero $\zeta$ of the channel amplitude is the frequency at which the
transmission from the system to the damped mode vanishes.
Equation~\eqref{eq:antidiag} fixes $G_{00}$, $G_{11}$ and $\re G_{01}$ and leaves
$\im G_{01}$ free; the condition $G\geq 0$ restricts it to an interval.
The corresponding channel decompositions are
\begin{align}
  \Pi(\omega)&=|u_1(\omega)|^2+|u_2(\omega)|^2,\notag\\
  u_1(\omega)&=\sqrt\gamma\,|g_1|\,(\omega-\re\zeta-\ii s),\notag\\
  u_2(\omega)&=\sqrt\gamma\,|g_1|\sqrt{(\im\zeta)^2-s^2}
  \label{eq:twomodefamily}
\end{align}
with $-|\im\zeta|\leq s\leq|\im\zeta|$.
At the end points $u_2=0$, and the zero of $u_1(z)$ is at $\zeta$ or at $\zeta^*$;
these are the realizations $(K,\bm g)$ and $(K,\bm g^*)$ of Sec.~\ref{sec:setup-ex}.
In between, the zero $\re\zeta+\ii s$ of $u_1(z)$ has moved toward the real axis,
and the deficit is made up by the second channel, whose amplitude $u_2$ does not
depend on frequency.
The realizations with $|s|<|\im\zeta|$ have $\Gamma>0$.
This is the segment of Fig.~\ref{fig:twomode}.

\subsection{Extreme points and single-jump realizations}
\label{sec:structure}

As shown in Appendix~\ref{app:extreme}, an extreme point of $\mathcal G(\Pi)$
of rank $\nu$ satisfies $\nu^2\leq 2d+1$, which is the Hermitian form of the bound of
Ref.~\cite{pataki1998}.
For $d\geq1$ it is stricter than the bound $\rank\Gamma\leq d+1$ of
Theorem~\ref{thm:real}(b), which holds for all points of $\mathcal G(\Pi)$.
For $d=1$ it allows only $\nu=1$, as in the two-mode example.
For $d\geq2$ extreme points with $\nu=2$ exist [Theorem~\ref{thm:real}(c)].
They are realizations with two jump operators that are not mixtures of others.

We next give the explicit form of the single-jump realizations.
The factorizations in Theorem~\ref{thm:real}(c), whose number was found in
Ref.~\cite{chua2017} for simple nonreal zeros, are not unique because the
modulus of $u(\omega)$ on the real axis does not change when a zero of $u(z)$ is
reflected across the real axis.
In a suitable basis, a single-jump realization takes the following form
(Appendix~\ref{app:onejump}): $H$ is a real Jacobi matrix with couplings $t_j>0$,
$\Gamma=\gamma\,\bm e_1\bm e_1^\dagger$ with $\gamma>0$, and $\bm g\in\mathbb C^n$ is a
general complex vector; we call this a \emph{one-end-damped chain}. In this form
\begin{equation}
  u(\omega)=\sqrt\gamma\,D(\omega)\,\bm e_1^\dagger R(\omega)\bm g ,
  \label{eq:transmission}
\end{equation}
so the zeros of $u(z)$ are the zeros of the transmission from the system
to the damped site.
The fact that the damping can be concentrated in one mode was shown in
Ref.~\cite{mullerstrunz2026}; in circuit theory it is Darlington's synthesis of a
lossless network terminated by a single resistor~\cite{darlington1939}.
The matrix $K=H-\ii\gamma\,\bm e_1\bm e_1^\dagger$ is determined by the poles of
$F(z)$, by the inverse spectral theorem for Jacobi matrices with a rank-one
imaginary part~\cite{arlinskii2006}, and is therefore the same for all
factorizations; they differ only in $\bm g$.
Indeed, let $A_{[j,n]}$ denote the submatrix of a matrix $A$ formed by the rows and columns
$j,\dots,n$. Then
\begin{equation}
  D(z)=\det(zI-H)+\ii\gamma\,\det\bigl(zI-H_{[2,n]}\bigr) ,
  \label{eq:DH}
\end{equation}
so the real and imaginary parts of the coefficients of $D(z)$, which is fixed by the poles,
determine the two determinants and $\gamma$, and the continued-fraction expansion of their ratio gives $H$.
Since $K^\T=K$ in this basis, replacing $\bm g$ by $\bm g^*$ leaves $F(z)$
unchanged and reflects all zeros of $u(z)$ across the real axis (see also
Appendix~\ref{app:onejump}).
The picture is thus that a given BCF has one chain $K$ with the damping at one end,
and up to $2^d$ ways of attaching the system to it.

Among the single-jump realizations, two are distinguished.
Let $P_{\min}$ ($P_{\max}$) be the matrix $P$ of Eq.~\eqref{eq:kyp} for the
single-jump realization in which all nonreal zeros of $u(z)$ lie in the lower
(upper) half plane. Then
\begin{equation}
  P_{\min}\leq P\leq P_{\max}
  \label{eq:extremal}
\end{equation}
for any $P$ that satisfies Eq.~\eqref{eq:kyp} (Appendix~\ref{app:extremal}).
This is the counterpart of the extremal solutions of the positive-real lemma
and the algebraic Riccati equation~\cite{willems1971}.
It has a simple physical meaning.
For a fixed initial amplitude vector \(\bm x_0\) in the reference realization,
the corresponding initial amplitudes in the realization specified by $X$ are $X\bm x_0$.
The total number of excitations emitted during free relaxation is therefore
$\|X\bm x_0\|^2=\bm x_0^\dagger P\bm x_0$ [Eq.~\eqref{eq:emissionP}],
which is minimized (maximized) by $P_{\min}$ ($P_{\max}$) for every $\bm x_0$.

\subsection{Relation to previous constructions}
\label{sec:previous}

Theorem~\ref{thm:real} places several earlier constructions in one framework.

We begin with the construction in Ref.~\cite{mullerstrunz2026}.
For a stable $F(z)$ with distinct poles $z_j$, the spectral density is written
as $\tilde C(\omega)=|v(\omega)|^2$ with a spectral factor that reads, in our variables
(their exponents are $\ii z_j$),
\begin{equation}
  v(\omega)=-\ii\sum_{j=1}^n\frac{r_j}{z_j-\omega} ,
  \label{eq:msfactor}
\end{equation}
and a realization is constructed from the coefficients $r_j$.
Of the freedoms listed in the Supplemental Material of
Ref.~\cite{mullerstrunz2026}, the rescaling of the coupling vector in the
intermediate Ornstein--Uhlenbeck representation changes the realization
only by a unitary: it corresponds to the unitary $U$ in $X=UP^{1/2}$,
which we have factored out in Theorem~\ref{thm:real} and which leaves the
channel decomposition unchanged; and the replacement of the rank-one matrix
$r_jr_k^*$ by a positive matrix that leaves the coefficients of
exponentials in $C(t)$ unchanged corresponds to the choice of another channel matrix,
which has rank one if only the zeros of the spectral factor are chosen differently, 
and higher rank otherwise.
Theorem~\ref{thm:real} shows that there are no other freedoms.
Their construction fixes the nonreal zeros of $v(z)$ in the upper half plane.
These are the complex conjugates of the zeros of $u(z)$
(Appendix~\ref{app:onejump}), so that it is the realization $P_{\min}$.
If instead the coefficients $r_j$ are fitted directly, the zeros of $v(z)$
can lie in either half plane, and the result can be any of the single-jump realizations.

We next consider the construction based on quasi-Lindblad pseudomodes.
The starting representation in Ref.~\cite{huang2026} is
$C(t)=\bm l^\dagger e^{-\ii\Lambda t}\bm r$ obtained by fitting, with
$\Lambda=\diag(\omega_k-\ii\gamma_k)$ and $\gamma_k>0$. In general $\bm l\neq\bm r$,
and the representation is not a physical realization; it corresponds to
quasi-Lindblad pseudomodes~\cite{park2024}. 
In Ref.~\cite{huang2026}, it was shown that the condition
$Y>0$, $Y\bm r=\bm l$, $\ii(Y\Lambda-\Lambda^\dagger Y)\geq 0$ is sufficient for a
physical realization (coupled Lindblad pseudomodes) with the same number of modes, 
whose dissipator is given by a matrix $\Gamma$.
Conversely, if a physical realization $(K,\bm g)$ is obtained as $K=X\Lambda X^{-1}$,
$\bm g=X\bm r$, and $\bm g^\dagger=\bm l^\dagger X^{-1}$, then $Y=X^\dagger X$
satisfies the condition. For a minimal representation the
condition is therefore Eq.~\eqref{eq:kyp} with this unphysical representation
taken as the reference.
Hence the condition is solvable if and only if $\tilde C(\omega)\geq 0$ for all
real $\omega$, and choosing a solution $Y$ means choosing a channel decomposition.

Finally, Ref.~\cite{alford2026} found a one-parameter family of two-mode
models with the same BCF, in which negative damping rates also occur. The part of this
family with $\Gamma\geq0$ is the segment~\eqref{eq:twomodefamily}; their
criterion for damping both modes is discussed in Sec.~\ref{sec:positive}.

\section{Zeros and the placement of dissipation}
\label{sec:place}

By Theorem~\ref{thm:real} the freedom in realizing a BCF consists of the choice of
a channel decomposition and of a basis of modes.
We now ask how far this freedom can be used to move the dissipation: away from the
system, or onto all modes.
The answer is governed by the two kinds of zeros of $\Pi(z)$ that lower $d$ in
Eq.~\eqref{eq:d}, the zeros at infinity and the real zeros.

The number $k$ of pairs of zeros at infinity is the tail degree defined in
Sec.~\ref{sec:thm1}: the spectral density decays as $\omega^{-2(k+1)}$.
To describe where the dissipation is located, apply the Lanczos algorithm to $H$ with
starting vector $\bm\xi_1\equiv\bm g/\|\bm g\|$. It produces orthonormal vectors
$\bm\xi_1,\bm\xi_2,\dots$ that span the Krylov space of $H$ generated by $\bm g$; on
this space $H$ is tridiagonal, and the system couples only to the first site.
If the algorithm stops before $n$ steps, we complete these vectors to an
orthonormal basis of $\mathbb C^n$. We call this the \emph{chain seen by the system}.
Constructing this basis is a unitary transformation of the modes, which is possible
for any realization and is determined by $H$ and $\bm g$, up to phases and the choice of
the completion.

The following theorem relates the zeros of $\Pi(z)$ to the placement of the dissipation (see
Appendix~\ref{app:tail} for the proof).

\begin{theorem}
\label{thm:place}
Let $F(z)$ be stable of degree $n$ with tail degree $k$.
\begin{enumerate}
\item[(a)]
  In any physical realization $(H,\Gamma,\bm g)$, $k$ is the smallest non-negative integer $j$
  with $\Gamma H^j\bm g\neq0$.
  Consequently, in any minimal realization the first $k$ sites of the chain seen
  by the system are lossless, $\Gamma\bm\xi_j=0$ for $j\leq k$, and site $k+1$ is
  damped, $\bm\xi_{k+1}^\dagger\Gamma\bm\xi_{k+1}>0$.
\item[(b)]
  If $\omega_0$ is a real zero of $\Pi(z)$, then in any minimal realization
  \begin{equation}
    \Gamma R(\omega_0)\bm g=0 .
    \label{eq:dark}
  \end{equation}
\item[(c)] The following are equivalent:
  \begin{enumerate}
  \item[(c1)] $F(z)$ has a minimal realization in which $H$ is a real symmetric
    tridiagonal matrix, $\Gamma=\diag(\gamma_1,\dots,\gamma_n)$ with all
    $\gamma_j>0$, and $\bm g\in\mathbb C^n$;
  \item[(c2)] $F(z)$ has a physical realization, minimal or not, with $\Gamma>0$;
  \item[(c3)] $\Pi(z)$ has no real zeros and has degree $2n-2$, i.e.,
    \begin{equation}
      \begin{split}
        & \im F(\omega)>0 \quad (\omega\in\mathbb R),
        \\
        & \lim_{\omega\to\infty}\omega^2\im F(\omega)>0 .
      \end{split}
      \label{eq:spr}
    \end{equation}
  \end{enumerate}
\end{enumerate}
\end{theorem}

Theorem~\ref{thm:place}(a) concerns the zeros at infinity and is discussed in Sec.~\ref{sec:tail}.
Theorem~\ref{thm:place}(b) concerns the real zeros,
and Theorem~\ref{thm:place}(c) the condition under which all modes can be damped;
both are discussed in Sec.~\ref{sec:positive}.

\subsection{Zeros at infinity: distance to the dissipation}
\label{sec:tail}

Theorem~\ref{thm:place}(a) states that the decay of the spectral density at high
frequencies fixes where the dissipation can be.
As shown in Appendix~\ref{app:tailproof},
\begin{equation}
  \lim_{\omega\to\pm\infty}\omega^{2(k+1)}\im F(\omega)
  =\bm g^\dagger H^k\,\Gamma\,H^k\bm g .
  \label{eq:tailcoef}
\end{equation}
For $k=0$, Eq.~\eqref{eq:tailcoef} gives $\tilde C(\omega)=2\bm g^\dagger\Gamma\bm g/\omega^2+O(\omega^{-3})$,
an expansion used in Ref.~\cite{xiang2026}.
In the eigenbasis of $\Gamma$, if the system couples directly to
a mode with a positive damping rate, $\bm g^\dagger\Gamma\bm g>0$
and the spectral density decays as $\omega^{-2}$.
A faster decay thus means that the system couples only to undamped modes in this basis.

Theorem~\ref{thm:place}(a) implies, moreover, that
the spectral tail fixes the largest possible distance between the system and the
nearest dissipation to be equal to the tail degree $k$, 
and it is attained in any realization, whatever the channel decomposition, 
by the chain seen by the system.
In any orthonormal basis of modes, if the support of $\bm g$ and the support of
$\Gamma$ are at distance $\delta$ in the network defined by the nonzero entries of
$H$, then $\Gamma H^j\bm g=0$ for $j<\delta$, and hence $\delta\leq k$ because
$\Gamma H^k\bm g\neq0$.
This is the counterpart of the shortest-path rule for coupled-resonator
filters~\cite{amari1999,cameron2018}, which bounds the number of finite
transmission zeros by the length of the shortest path between source and load;
here the system coupling is the source and each jump operator is a load.
A chain of $n$ modes damped only at the far end has the largest possible tail
degree, $k=n-1$; it is characterized in Sec.~\ref{sec:endchain}.

If the poles $z_j$ are distinct, the condition on the tail degree can also be expressed
through the coefficients $r_j$ of the spectral factor in Eq.~\eqref{eq:msfactor}.
In the expansion of $v(\omega)$ in powers of $1/\omega$, the coefficient of
$\omega^{-(l+1)}$ is $\ii\sum_jr_jz_j^l$. Hence the tail degree satisfies
$k\geq q$ if and only if
\begin{equation}
  \sum_{j=1}^nr_j\,z_j^l=0\qquad(l=0,1,\dots,q-1).
  \label{eq:moments}
\end{equation}
In Ref.~\cite{mullerstrunz2026}, it was found that a realization in which the damped mode does not
couple directly to the system requires $\sum_jr_j=0$, and it was stated that a chain
damped only at its last mode cannot be constructed in general.
This is the case $l=0$ of Eq.~\eqref{eq:moments}, i.e.,
$\lim_{\omega\to\infty}\omega^2\tilde C(\omega)=0$, and it is the first of
the $n-1$ conditions required for a chain of $n$ modes damped only at the far end.
By Theorem~\ref{thm:place}(a) the obstruction is independent of the construction. Since the
first statement of the theorem holds for any physical realization, additional modes do not
remove it either: the spectral density of a chain of $M$ modes that couples to the system
at one end and is damped only at the other always decays as $\omega^{-2M}$.

In the two-mode example~\eqref{eq:twomode} with $g_1=0$, the system couples only to the undamped mode.
The transmission zero has moved to infinity: $\Pi(\omega)=\gamma t_1^2|g_2|^2$ is
constant, $k=1$, and $\tilde C(\omega)$ decays as $\omega^{-4}$.

\subsection{Real zeros: can all modes be damped?}
\label{sec:positive}

Section~\ref{sec:tail} shows how far from the system the dissipation must be.
We now ask whether the dissipation can be placed on all modes, i.e.,
whether there is a realization with $\Gamma>0$.
For example, nearest-neighbor chains with a strictly positive damping rate on every site are the form
used in the optimization of auxiliary oscillators~\cite{mascherpa2020}.

Zeros at infinity and real zeros both exclude such a realization
[(c2)$\Rightarrow$(c3) of Theorem~\ref{thm:place}(c)].
Theorem~\ref{thm:place}(a) and (b) tell where the damping is absent in a minimal realization.
If $\Pi(z)$ has the tail degree $k\geq1$, the first $k$ sites of the chain seen by the system 
are lossless [Theorem~\ref{thm:place}(a)].
If $\Pi(z)$ has a real zero $\omega_0$, Eq.~\eqref{eq:dark} of Theorem~\ref{thm:place}(b) means
that the response $R(\omega_0)\bm g$ of the network driven at $\omega_0$ is a dark state,
which couples to no jump operator: at this frequency the network emits into no channel.
Theorem~\ref{thm:place}(c) states that there are no other obstructions.

Condition~\eqref{eq:spr} is the frequency-domain criterion for strict
positive realness~\cite{ioannou1987} applied to $\Phi(s)=-\ii F(\ii s)$.
For minimal realizations, the necessity of (c3) for $\Gamma>0$
also follows from Theorem~\ref{thm:real}(b):
since $\Gamma>0$ implies $\rank\Gamma=n$, the bound $\rank\Gamma\leq d+1$
requires $d=n-1$, which is (c3).
The nontrivial statement is that the network can even
be chosen as a nearest-neighbor chain [(c3)$\Rightarrow$(c1)].
Counting parameters makes it plausible: fixing the basis in which $\Gamma$ is
diagonal and requiring $H$ to be tridiagonal imposes $(n-1)(n-2)$ real conditions
on the $(n-1)^2$-dimensional realization space, leaving $n-1$ parameters.
The proof in Appendix~\ref{app:positive} starts from a one-end-damped chain and shows
that damping can be switched on at the other sites while $F(z)$ is kept fixed.
The proof shows more: near the one-end-damped chain of $P_{\min}$
[Eq.~\eqref{eq:extremal}], the rates $\gamma_2,\dots,\gamma_n$ can be prescribed
arbitrarily as sufficiently small positive numbers, so that the realizations in (c1)
form a family with at least $n-1$ parameters.

For $n=2$, any minimal realization with $\Gamma>0$ takes the form (c1) in the eigenbasis of
$\Gamma$, up to a diagonal unitary transformation. This case was studied for a symmetric spectral density,
$\tilde C(-\omega)=\tilde C(\omega)$, in Ref.~\cite{alford2026}, where $\Gamma>0$ was found
to be possible if and only if the spectral density is positive everywhere. Condition (c3)
shows that the tail condition $\lim_{\omega\to\infty}\omega^2\im F(\omega)>0$ is needed in
addition: at the boundary of their parameter region, the spectral density can be positive
everywhere but decay as $\omega^{-4}$, and $\Gamma>0$ is then impossible.
Theorem~\ref{thm:place}(c) settles the case of general $n$, which was left open there.

Theorem~\ref{thm:place}(c) guarantees the existence of minimal
realizations with $\Gamma>0$, but not that the damping rates can be large.
In fact, the zeros of $\Pi(z)$ also impose quantitative bounds
on the smallest damping rate $\lambda_{\min}(\Gamma)$ (the smallest eigenvalue of $\Gamma$).
Let $\zeta$ be a zero of $\Pi(z)$ in the lower half plane.
Then, in any minimal realization,
\begin{equation}
  \lambda_{\min}(\Gamma)<|\im\zeta|.
  \label{eq:boundzero}
\end{equation}
To see this, note that $\Pi(\zeta)=0$ implies
$F(\zeta)=F(\zeta^*)^*$, since the analytic continuation of
$\Pi(\omega)$ is
\begin{equation}
  \Pi(z)=D(z)D(z^*)^*\frac{F(z)-F(z^*)^*}{2\ii}
\end{equation}
and $\zeta$ is not a pole of $F(z)$, because $\Pi(z)\neq0$ at every pole of $F(z)$.
Since $\im F(\zeta^*)>0$, Eq.~\eqref{eq:imF} gives
\begin{align}
  0>\im F(\zeta)
  &=\bm g^\dagger R(\zeta)^\dagger
    (\Gamma+\im\zeta\,I)R(\zeta)\bm g \notag\\
  &\geq \bigl[\lambda_{\min}(\Gamma)-|\im\zeta|\bigr]
    \|R(\zeta)\bm g\|^2 ,
\end{align}
which proves Eq.~\eqref{eq:boundzero}.
Another bound follows from Eq.~\eqref{eq:tailcoef}:
\begin{equation}
  \lambda_{\min}(\Gamma)\leq\frac{\bm g^\dagger\Gamma\bm g}{\|\bm g\|^2}
  =\frac{1}{C(0)}\lim_{\omega\to\infty}\omega^2\im F(\omega).
  \label{eq:boundtail}
\end{equation}
Thus the smallest damping rate must vanish as a zero approaches
the real axis or as the coefficient of the $\omega^{-2}$ tail vanishes.
We illustrate both cases numerically in Sec.~\ref{sec:ex2}.

When the BCF is obtained by fitting, condition (c3) may fail even if the target
spectral density is positive everywhere, because the spectral polynomial of the fitted
function may have real zeros. If $\Pi(\omega)=c\prod_i|\omega-\zeta_i|^2$ is fitted through its zeros,
it depends on $\im\zeta_i$ only through $(\im\zeta_i)^2$. A real zero is therefore a
stationary point of any fitting error with respect to $\im\zeta_i$,
and it can be optimal when the fit gains from making the spectral density
as small as possible near $\re\zeta_i$, i.e.,
when the positivity of $\Pi(\omega)$ is the active constraint there.
This happens
when the target is smaller than a rational function of the given degree can follow, 
for example at negative frequencies at zero temperature (Example~3)
or in tails that decay faster than any power of $\omega$.
Best fits with a given number of modes may thus have real zeros of $\Pi(z)$ and violate condition (c3). Imposing a positive lower bound on the damping rates
can then increase the fitting error.

In the two-mode example, by Eq.~\eqref{eq:twomodePi}, everything is decided by the position of the
transmission zero $\zeta=\epsilon_2-t_1g_2/g_1$.
If $g_2/g_1$ is not real, $\zeta$ is not real and $d=1$: the realization space is
the segment~\eqref{eq:twomodefamily}, and every interior point gives a fully
damped two-mode chain after diagonalizing $\Gamma$.
If $g_2/g_1$ is real, $\zeta$ is a real zero and $d=0$: the segment shrinks to a
point, and the chain~\eqref{eq:twomode} is the only minimal realization, up to a
unitary transformation of the modes [Theorem~\ref{thm:real}(b)].
The dark state of Eq.~\eqref{eq:dark} is the undamped
mode: $(K-\zeta I)\bm e_2$ is proportional to $\bm g$, so driving at
$\omega=\zeta$ excites mode 2 only.
If $g_1=0$, $\Pi(z)$ has no real zero, but $\Gamma>0$ is impossible because of the
tail.

\section{Local coupling and local dissipation}
\label{sec:endchain}

In Sec.~\ref{sec:tail} the system coupled only to the first site of the chain seen
by the system, but $\Gamma$ was a general matrix apart from vanishing on the first
$k$ sites; in Sec.~\ref{sec:positive} the dissipation
was site-local, but $\bm g$ was a general vector.
The most local network has both properties: the system couples to the first site
of a nearest-neighbor chain, and each site has its own damping.
Thus $\bm g=\sqrt\alpha\,\bm e_1$ with $\alpha>0$, $H$ is a real Jacobi matrix with
couplings $t_j>0$, and $\Gamma=\diag(\gamma_1,\dots,\gamma_n)$ with
$\gamma_j\geq 0$. We call this
an \emph{end-coupled chain}. It is always minimal, because $t_j>0$ implies that the vectors
$K^j\bm e_1$ ($j=0,\dots,n-1$) span $\mathbb C^n$, and so do the vectors
$(K^\dagger)^j\bm e_1=(K^j\bm e_1)^*$. With $\sigma_j=\epsilon_j-\ii\gamma_j$ the diagonal
entries of $K$, one has $F(z)=\alpha\,F_1(z)$ with the continued fraction
(J-fraction~\cite{wall1948})
\begin{align}
  F_j(z)&=\frac{1}{\sigma_j-z-t_j^2\,F_{j+1}(z)},
  \label{eq:jfrac}
  \\
  F_n(z)&=\frac{1}{\sigma_n-z}.\notag
\end{align}
The coefficients $(\alpha;\sigma_1,\dots,\sigma_n;t_1^2,\dots,t_{n-1}^2)$ are uniquely
determined by $F(z)$~\cite{wall1948,beckermann2001}: one has
$\alpha=-\lim_{z\to\infty}zF(z)$, and $\sigma_j$ and $t_j^2$ are read off successively
from the expansion
\begin{equation}
  \frac{1}{F_j(z)}+z=\sigma_j+\frac{t_j^2}{z}+O(z^{-2}) .
  \label{eq:extract}
\end{equation}
Unlike the networks of Sec.~\ref{sec:place}, an end-coupled chain is therefore fixed
by the BCF. The question is which BCFs it can represent. The following theorem addresses this
question (see Appendix~\ref{app:jfrac} for the proof).

\begin{theorem}
\label{thm:endchain}
\begin{enumerate}
\item[(a)] The functions $F(z)$ of minimal physical realizations with $n$ modes,
  i.e., the stable, strictly proper rational functions of degree $n$ with $\im F(\omega)\geq0$, are
  determined by $4n-1$ real parameters. Those realized by end-coupled chains
  satisfy $n-1$ independent real equations among them, i.e., they form a family of
  dimension $3n$ and codimension $n-1$.
\item[(b)] Let $F(z)$ be stable of degree $n$ with tail degree $k$.
  Then $F(z)$ is realized by an end-coupled chain damped only at site $m$
  if and only if $k=m-1$ and the function $F_m(z)$ obtained after $m-1$ steps
  of the procedure~\eqref{eq:extract} satisfies
  \begin{equation}
    \im F_m(\omega)=\kappa\,|F_m(\omega)|^2\qquad(\omega\in\mathbb R)
    \label{eq:singlesite}
  \end{equation}
  for some $\kappa>0$.
  Then the finite zeros of $\Pi(z)$ are $n-m$ real zeros of multiplicity two, and the
  minimal realization is unique up to a unitary transformation of the modes.
\end{enumerate}
\end{theorem}

The $4n-1$ parameters in Theorem~\ref{thm:endchain}(a) are, for instance, 
the real and imaginary parts of the $n$ poles of $F(z)$ ($2n$ numbers) 
and the $2n-1$ real coefficients $\{\pi_l\}_{l=0}^{2n-2}$ of
$\Pi(\omega)$ [Eq.~\eqref{eq:antidiag}].
The $n-1$ equations have the following simple form. 
Apart from exceptional cases, the procedure~\eqref{eq:extract} applied to
a general resolvent function $F(z)$ gives $F(z)=\alpha\,\bm e_1^\T(T-zI)^{-1}\bm e_1$,
where $T$ is a tridiagonal symmetric matrix
with diagonal entries $\sigma_j$ and off-diagonal entries $\sqrt{\tau_j}$;
complex numbers $\tau_j$ appear in the place of $t_j^2$ for a general $F(z)$~\cite{wall1948,beckermann2001}.
The $n-1$ equations are $\im\tau_j=0$ ($j=1,\dots,n-1$) [in addition, inequality conditions are required for end-coupled chains; see Eq.~\eqref{eq:endclass}].

If they are violated, the dissipation matrix $\Gamma=-\im T$ (taken entry by entry) of the
chain with $K=T$ has a nonzero entry $-\im\sqrt{\tau_j}$ between sites $j$ and $j+1$, and thus
the dissipation is no longer site-local.
If $-\im T\geq0$, the chain is still a physical realization,
with dissipation shared by neighboring sites; otherwise it is a
quasi-Lindblad representation~\cite{park2024}.

Theorem~\ref{thm:endchain}(b) describes the end-coupled chains with a single damped site.
For any end-coupled chain, the spectral polynomial is (Appendix~\ref{app:Piend})
\begin{equation}
  \Pi(\omega)=\alpha\sum_{j=1}^n\gamma_j\Bigl(\prod_{i<j}t_i^2\Bigr)\,
  \bigl|d_{j+1}(\omega)\bigr|^2 ,
  \label{eq:Piend}
\end{equation}
where $d_{j+1}(z)=\det(zI-K_{[j+1,n]})$ and $d_{n+1}(z)=1$. 
As in Eq.~\eqref{eq:DH}, $K_{[j+1,n]}$ is the matrix $K$ of the part of the chain
beyond site $j$, i.e., of the sites $j+1,\dots,n$ without their coupling to site $j$.
Equation~\eqref{eq:Piend} is a channel decomposition with one channel for each damped site.
The amplitude of the channel of site $j$ is proportional to $d_{j+1}(z)$, so that its zeros
are the eigenvalues of $K_{[j+1,n]}$, which are complex in general. If only site $m$ is
damped, the sites beyond it are lossless, $K_{[m+1,n]}=H_{[m+1,n]}$,
so that these eigenvalues are real, and Eq.~\eqref{eq:Piend} reduces to
\begin{equation}
  \Pi(\omega)=\alpha\gamma\Bigl(\prod_{i<m}t_i^2\Bigr)
  \bigl[\det\bigl(\omega I-H_{[m+1,n]}\bigr)\bigr]^2 ,
  \label{eq:Pisingle}
\end{equation}
with the determinant equal to $1$ for $m=n$. Here $\kappa=\gamma$ in
Eq.~\eqref{eq:singlesite}.
The $m-1$ lossless sites before site $m$ give the tail degree, and the eigenvalues
of the lossless sites beyond it are the real zeros of $\Pi(z)$.
At such a real zero $\omega_0$ the response $R(\omega_0)\bm g$ vanishes at site $m$: the
lossless tail acts as a side-coupled resonator that cancels the amplitude at the
damped site, which is the dark state of Eq.~\eqref{eq:dark}.

The two ends of the family of end-coupled chains are special cases.
For the far-end damped chain ($m=n$), Eq.~\eqref{eq:singlesite} holds automatically,
and the condition of Theorem~\ref{thm:endchain}(b) is $k=n-1$, i.e., $\Pi(\omega)$ is constant; this chain has
the largest tail degree, and its spectral density corresponds to the all-pole response of a
resistively terminated LC ladder in circuit theory.
For the near-end damped chain ($m=1$), $F_1(z)=F(z)/\alpha$, and
Eq.~\eqref{eq:singlesite} reads $\im F(\omega)=(\gamma/\alpha)\,|F(\omega)|^2$, which is
equivalent to
$|1+2\ii(\gamma/\alpha)F(\omega)|=1$ on the real axis: $1+2\ii(\gamma/\alpha)F(\omega)$
is the reflection coefficient of a lossless resonator network seen through the
damped site, and it has modulus one because the network absorbs nothing.

For $m<n$ the zeros of $\Pi(z)$ alone do not identify these chains.
The functions with $k=m-1$, $r=n-m$, and $d=0$ form a family of dimension
$3n-m+1$ ($2n$ parameters for the poles, $n-m$ for the real zeros, and one for the
overall factor), whereas a chain damped at site $m$ has $2n+1$ parameters; the
remaining $n-m$ conditions are contained in Eq.~\eqref{eq:singlesite}.
A function of the larger family has a unique realization with a single jump
operator [Theorem~\ref{thm:real}(b)], but this jump operator in general extends
over several sites of the chain seen by the system.
Conversely, with several damped sites a real zero has to be a common zero of all
channels in Eq.~\eqref{eq:Piend}, which generically does not occur.
By Eq.~\eqref{eq:Pisingle}, an end-coupled chain damped at a single site has zeros of $\Pi(z)$
only on the real axis and at infinity; zeros off the real axis require several damped sites.

Although coupling and dissipation cannot both be made strictly local in general,
one can always choose a realization in which both are confined to the first two sites of a band matrix.
For a single-jump realization $\Gamma=\gamma\bm\chi\bm\chi^\dagger$, orthogonalizing
$\bm g,\bm\chi,H\bm g,H\bm\chi,H^2\bm g,\dots$ in this order makes $H$ a band matrix of half
bandwidth 2, with $\bm g$ and $\Gamma$ supported on the first two sites.
In general the half bandwidth is at most $1+\rank\Gamma$, by the standard
property of the block Lanczos algorithm.

The two-mode example~\eqref{eq:twomode} with $g_2=0$ is an end-coupled chain damped at
the near end ($m=1$). The simplest instance, $\epsilon_1=\epsilon_2=0$, gives
\begin{equation}
  F(z)=\frac{-|g_1|^2z}{z^2+\ii\gamma z-t_1^2},
\end{equation}
for which $F(0)=0$: by Theorem~\ref{thm:place}(c), this BCF has no realization with
$\Gamma>0$, whatever the coupling vector and the form of $H$.
For $g_1=0$ the chain is end-coupled at mode 2 and damped at the far end ($m=2$).
In both cases it is the only minimal realization, up to a unitary transformation of the modes.

\section{Numerical examples}
\label{sec:numerics}

This section illustrates the results with concrete correlation functions.
Example 1 displays the realization space of a BCF (Theorem~\ref{thm:real}).
Example 2 moves zeros of $\Pi(z)$ toward the real axis or to infinity, where
condition (c3) of Theorem~\ref{thm:place} fails, and measures how much damping all
modes can share.
Example 3 fits the spectral density $\tilde C_{\mathrm{bath}}(\omega)$
of an Ohmic bath at zero temperature
with the classes of realizations of Secs.~\ref{sec:place} and \ref{sec:endchain}.
Throughout, we use units in which $\|\bm g\|=C(0)^{1/2}$,
the strength of the coupling to the system, equals $1$; in Example 3,
where $\tilde C(\omega)$ is a fit to $\tilde C_{\mathrm{bath}}(\omega)$,
we set $C_{\mathrm{bath}}(0)^{1/2}=1$ instead.

\subsection{Example 1: the realization space}
\label{sec:ex1}

\begin{figure*}[t]
\includegraphics[width=\textwidth]{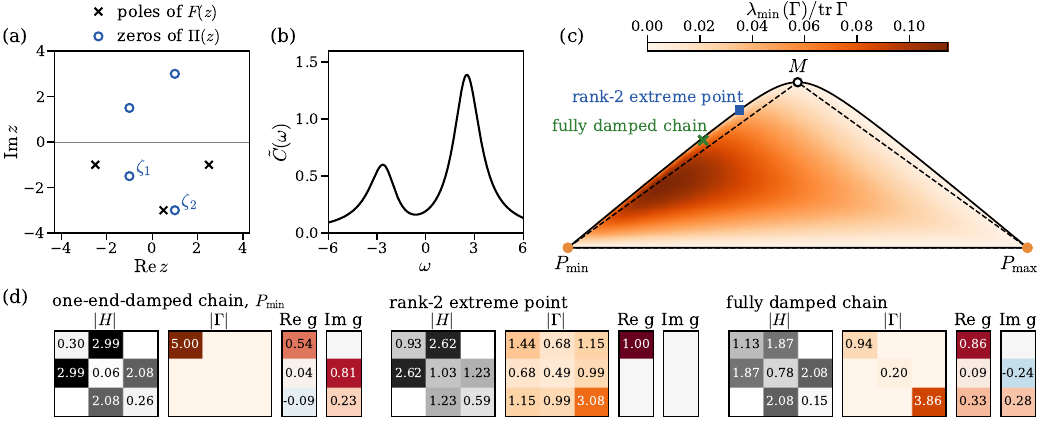}
\caption{Example 1: realizations of a BCF with $n=3$ and $d=2$.
(a)~Poles of $F(z)$ (crosses) and zeros of $\Pi(z)$ (circles).
(b)~Spectral density $\tilde C(\omega)$.
(c)~Two-dimensional section of the realization space $\mathcal G(\Pi)$ through the
single-jump realizations $P_{\min}$ and $P_{\max}$ (filled circles) and the
centroid of the four single-jump realizations. $M$ (open circle) is the midpoint of
the other two single-jump realizations, which lie off the plane. The solid curve is the boundary of the section. The dashed triangle
is the intersection of the plane with the convex hull of the four single-jump
realizations. The blue square marks an extreme point of rank 2, and the green
cross the fully damped ($\Gamma>0$) nearest-neighbor chain on the section. 
Color represents $\lambda_{\min}(\Gamma)/\tr\Gamma$. Lengths and angles in the
section have no strict meaning because they depend on the choice of the basis $\bm m(z)$.
(d)~$|H|$, $|\Gamma|$ (entrywise modulus), $\re\bm g$, and $\im\bm g$ of three realizations: the
one-end-damped chain of $P_{\min}$, the rank-2 extreme point of (c) in the basis of
the chain seen by the system, and the fully damped nearest-neighbor chain of (c). Blank cells are zero. The global phase of $\bm g$ is chosen so that its first nonzero entry is
positive. Units are such that $\|\bm g\|=1$.}
\label{fig:space}
\end{figure*}

In Example 1 we take $n=3$ and prescribe $F(z)$ through its poles
\begin{equation}
  z_1=-2.5-\ii,\quad z_2=2.5-\ii,\quad z_3=0.5-3\ii
  \label{eq:ex1poles}
\end{equation}
and the zeros $\zeta_1,\zeta_1^*,\zeta_2,\zeta_2^*$ of $\Pi(z)$, with
$\zeta_1=-1-1.5\ii$ and $\zeta_2=1-3\ii$ [Fig.~\ref{fig:space}(a)]; the overall factor of $\Pi(z)$ is fixed by
$\|\bm g\|=1$.
Shifting all poles and zeros by the same real frequency $\bar\omega$ changes $K$ by
$\bar\omega I$ and $C(t)$ by the factor $e^{-\ii\bar\omega t}$,
and leaves the realization space unchanged up to a shift of the frequency origin;
the frequencies here may therefore be read as measured from a reference frequency,
for example as detunings in a rotating frame.
With $D(z)=\prod_j(z-z_j)$, the representation
$F(z)=\pi^{-1}\int\im F(\omega)\,(\omega-z)^{-1}\dd\omega$ for $\im z > 0$ and
$\im F(\omega)=\Pi(\omega)/|D(\omega)|^2$ give
\begin{equation}
  F(z)=\sum_{j=1}^3\frac{\rho_j}{z_j-z},\qquad
  \rho_j=\frac{-2\ii\,\Pi(z_j)}{D'(z_j)\,D(z_j^*)^*} .
\end{equation}
The spectral density [Fig.~\ref{fig:space}(b)] has two peaks near $\omega=\pm2.5$
and a dip near $\omega=-0.6$ produced by $\zeta_1$.
Here $k=r=0$ and $d=2$, so that by Theorem~\ref{thm:real} $\mathcal G(\Pi)$ is four-dimensional 
and there are four single-jump realizations, labeled by the half planes in which the zeros of
$u(z)$ are chosen from the two pairs. The single-jump realizations with both zeros
of $u(z)$ in the lower and in the upper half plane, $u(z)\propto(z-\zeta_1)(z-\zeta_2)$
and $u(z)\propto(z-\zeta_1^*)(z-\zeta_2^*)$, are $P_{\min}$ and $P_{\max}$ of
Eq.~\eqref{eq:extremal}. The other two have $u(z)\propto(z-\zeta_1)(z-\zeta_2^*)$ and
$u(z)\propto(z-\zeta_1^*)(z-\zeta_2)$.

Figure~\ref{fig:space}(c) shows a two-dimensional section of $\mathcal G(\Pi)$.
Its plane passes through $P_{\min}$, $P_{\max}$, and the centroid of the four
single-jump realizations; it therefore contains the midpoint $M$ of the other two single-jump realizations,
which lie on opposite sides of the plane. The four single-jump realizations span a
tetrahedron, whose intersection with the plane is the dashed triangle. The section
extends beyond this triangle: the realizations in this region are not mixtures of
single-jump realizations. Apart from $P_{\min}$ and $P_{\max}$, its boundary
consists of realizations with two jump operators.
The blue square marks the boundary point farthest outside the triangle, which has rank 2.
A boundary point of the section need not be an extreme point of $\mathcal G(\Pi)$,
but for this rank-2 point the criterion of Lemma~\ref{lem:extreme} (Appendix~\ref{app:extreme})
confirms numerically that it is; it is an example of the extreme points of rank 2
whose existence is guaranteed by Theorem~\ref{thm:real}(c).
The color shows the ratio $\lambda_{\min}(\Gamma)/\tr\Gamma$ of the smallest damping
rate to the total, $\tr\Gamma=5$. It is
positive exactly in the interior, where $\Gamma>0$, and vanishes on the boundary.

Figure~\ref{fig:space}(d) shows three realizations of the same BCF.
The first one is the one-end-damped chain of $P_{\min}$.
$P_{\max}$, which is not shown, has the same $K=H-\ii\Gamma$ as that
of $P_{\min}$, and its coupling vector is the complex conjugate
(Sec.~\ref{sec:structure}).
The second realization is the rank-2 extreme point shown in the basis of the chain seen by the system:
the system couples to a single site, and the dissipation is spread over all sites.
Nevertheless, $\Gamma$ has a zero eigenvalue: one superposition of the three sites is undamped.
The third realization is a fully damped ($\Gamma>0$) nearest-neighbor chain of the form (c1)
of Theorem~\ref{thm:place}(c). For $n=3$ a realization can be brought to this form if
and only if, in an eigenbasis of $\Gamma$, one off-diagonal entry of $H$ vanishes:
ordering the eigenvectors so that this entry is $H_{13}$ makes $H$ tridiagonal, and
the phases of the other two entries are removed by a diagonal unitary. These are two
real conditions, so that such realizations are expected at isolated points
of a two-dimensional section. In our numerical search, we find only one such point on the
section of Fig.~\ref{fig:space}(c) (green cross).
It lies in the interior, close to the boundary, with $\lambda_{\min}(\Gamma)/\tr\Gamma=0.040$,
and outside the dashed triangle, so that it is not a mixture of single-jump realizations.

\subsection{Example 2: zeros approaching the real axis or infinity}
\label{sec:ex2}
In Example 2 the poles of $F(z)$ are those of Example 1, Eq.~\eqref{eq:ex1poles}. The zeros of
$\Pi(z)$, in contrast, are moved toward the boundary of the set of functions
realizable with $\Gamma>0$, i.e., toward functions that violate condition (c3) of
Theorem~\ref{thm:place}. We consider two ways of doing so. In the first,
$\zeta_1=-1-\ii\eta$ approaches the real axis as $\eta\to0$; in the second,
$\zeta_2=e^{\ii\arg(1-3\ii)}/\epsilon$ moves to infinity as $\epsilon\to0$, so that the
degree of $\Pi(z)$ drops and the tail degree becomes $k=1$. Both start from the
$F(z)$ of Example 1 ($\eta=1.5$, $\epsilon=1/\sqrt{10}$). 

\begin{figure}[t]
\includegraphics[width=\columnwidth]{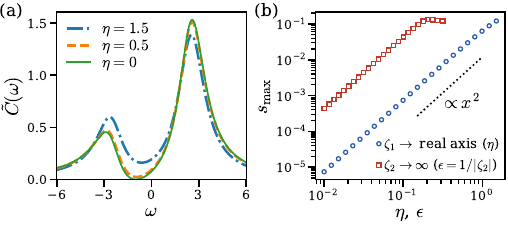}
\caption{Example 2: zeros of $\Pi(z)$ approaching the real axis or infinity, with
the poles of Example 1.
(a)~Spectral density for $\zeta_1=-1-\ii\eta$ with $\eta=1.5$, $0.5$,
and $0$.
(b)~Largest uniform damping $s_{\max}$ [Eq.~\eqref{eq:smax}] as $\zeta_1$
approaches the real axis (circles, versus $\eta$) and as $\zeta_2$ moves to infinity
(squares, versus $\epsilon=1/|\zeta_2|$). 
The dotted line is proportional to the square of the abscissa.
Units are such that $\|\bm g\|=1$.}
\label{fig:ex2}
\end{figure}

As $\zeta_1$ approaches the
real axis, the dip of the spectral density deepens until it touches zero for $\eta=0$
[Fig.~\ref{fig:ex2}(a)].

For each value of $\eta$ and $\epsilon$ we compute
\begin{equation}
  s_{\max}=\max_{G\in\mathcal G(\Pi)}\frac{\lambda_{\min}(\Gamma)}{\tr\Gamma},
  \label{eq:smax}
\end{equation}
which measures how uniformly all modes can be damped. Since $\tr\Gamma$ is constant on
$\mathcal G(\Pi)$, $\lambda_{\min}(\Gamma)\geq s\,\tr\Gamma$ is the linear
matrix inequality $Q(P)-s(\tr\Gamma)P\geq0$ for fixed $s$, and $s_{\max}$ is obtained
numerically by bisection in $s$ combined with semidefinite programming.
Figure~\ref{fig:ex2}(b) shows that $s_{\max}=0$ in both limits, in accordance with Theorem~\ref{thm:place}(c), and further shows that it approaches zero quadratically.
Thus the damping that can be put on all modes
decreases as $\eta^2$ and as $\epsilon^2$.
This is consistent with the bounds~\eqref{eq:boundzero} and \eqref{eq:boundtail}.

\subsection{Example 3: an Ohmic bath at zero temperature}
\label{sec:ex3}
In Example 3, we consider the spectral density of an Ohmic bath at zero temperature,
which is given by
\begin{equation}
  \tilde C_{\mathrm{bath}}(\omega)=2\pi\,C_0\,\frac{\omega}{\omega_c^2}\,e^{-\omega/\omega_c}\,\theta(\omega),
  \label{eq:ohmic}
\end{equation}
with $C_0=C_{\mathrm{bath}}(0)=1$ and $\omega_c=1$ in our units. 
It vanishes on the whole negative axis and gives an extreme case
of a spectral density with real zeros. 
We fit it with $n$ modes in the four classes of $\tilde C(\omega)$
of Secs.~\ref{sec:place} and \ref{sec:endchain}:
unconstrained physical realizations (U), parametrized by the poles
and by $\Pi(\omega)=c\prod_{i=1}^{n-1}|\omega-\zeta_i|^2$, which covers all
$4n-1$ parameters; fully damped nearest-neighbor chains in which all damping rates are at least
a given positive value $\gamma_{\min}$ [FD, Theorem~\ref{thm:place}(c)];
end-coupled chains (EC, Theorem~\ref{thm:endchain});
and chains damped only at the far end [FE, Theorem~\ref{thm:endchain}(b) with $m=n$],
for which $\tilde C(\omega)=2c/|D(\omega)|^2$.
The fitting error is evaluated by
\begin{equation}
  E=\frac{\|\tilde C-\tilde C_{\mathrm{bath}}\|_2}{\|\tilde C_{\mathrm{bath}}\|_2},
  \label{eq:errE}
\end{equation}
with the $L^2$ norm $\|\cdots\|_2$ on the whole real axis of $\omega$;
by Parseval's equality it is also the
relative $L^2$ error of $C(t)$ on the whole time axis, without a cutoff time.
The fits are nonlinear least-squares fits from many starting points; the errors
shown below are therefore upper bounds on the best errors in each class.

\begin{figure}[t]
\includegraphics[width=\columnwidth]{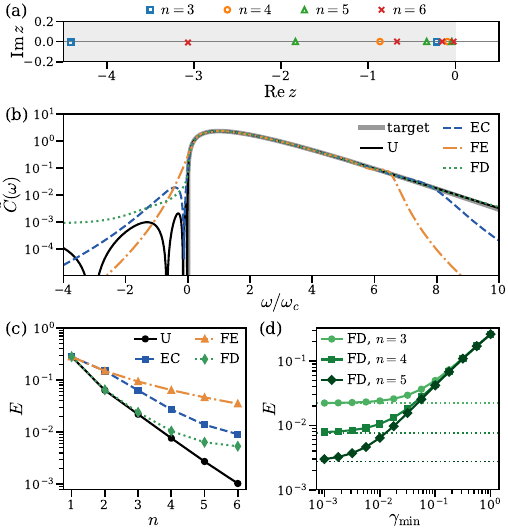}
\caption{Example 3: fits of the zero-temperature Ohmic spectral density
\eqref{eq:ohmic}.
(a)~Zeros $\zeta_i$ of $\Pi(\omega)=c\prod_{i=1}^{n-1}|\omega-\zeta_i|^2$ near the real axis
for the unconstrained fits (U) with $n=3$ to $6$ modes; zeros
outside the window are not shown. The shaded half plane $\re z<0$ lies over the
negative frequencies, at which the target vanishes.
(b)~Target and fits with $n=6$: unconstrained (U),
end-coupled chain (EC), chain damped only at the far end (FE), and fully damped
chain with $\gamma_j\geq\gamma_{\min}=0.01$ (FD). The dips of U
at negative $\omega$ correspond to the zeros for $n=6$ in (a).
(c)~Fitting error $E$ [Eq.~\eqref{eq:errE}] versus $n$; FD with $\gamma_j\geq\gamma_{\min}=0.01$.
(d)~Fitting error of fully damped chains versus $\gamma_{\min}$ for $n=3$, $4$, $5$; the
dotted horizontal lines are the errors of U with the same $n$.
Units are such that $C_{\mathrm{bath}}(0)=1$.}
\label{fig:ex3}
\end{figure}

The best unconstrained fits place the zeros of $\Pi(z)$ on the negative real axis
[Fig.~\ref{fig:ex3}(a)]; for $n=6$ four of the five $\zeta_i$ lie on or very close
to the negative real axis ($-3.07$, $-0.67$, $-0.15$, and $-0.02$),
and the remaining one is nonreal ($18.2-2.5\ii$; not shown).
As expected from Sec.~\ref{sec:positive} for a target that vanishes at negative
frequencies, $\Pi(z)$ of these fits has zeros on or near the real axis,
which forces the smallest damping rate to vanish or be small in minimal realizations [Eq.~\eqref{eq:boundzero}].

Figure~\ref{fig:ex3}(b) compares the spectral densities of the fits with $n=6$. U
follows the target down at negative frequencies, with dips at its real zeros. FD,
which cannot have real zeros, stays finite there.
Among end-coupled chains, the best fit we found for each $n=3,\dots,6$
has damping only at site $n-1$. By Eq.~\eqref{eq:Pisingle} it
has tail degree $k=n-2$ and a double real zero of $\Pi(z)$ at the frequency $\epsilon_n$
of the lossless last site ($-0.66$, $-0.26$, $-0.15$, and $-0.12$ for $n=3$ to $6$).
The chain thus spends its zeros as the target requires: those at infinity give the
fast decay at large $\omega$, and the real one, a dark state, suppresses negative
frequencies. Unlike U, however, it has only one zero on the negative axis. FE, for
which $\Pi(z)$ has no finite zeros, departs from the target in the high-frequency
tail.

Figure~\ref{fig:ex3}(c) shows the error $E$ plotted against the number of modes $n$.
In U the error decreases rapidly with $n$.
FD with $\gamma_{\min}=0.01$ is close to U for small $n$
but levels off for $n=5$ and $n=6$.
End-coupled chains have errors three to nine times those of U for $n\geq3$, in line
with the codimension $n-1$ of Theorem~\ref{thm:endchain}. Moving the damped site $m$
toward the system gives more real zeros but larger errors ($E=0.014$, $0.025$, and
$0.058$ for $m=4$, $3$, $2$ at $n=6$; not shown in Fig.~\ref{fig:ex3}): in an
end-coupled chain the real zeros are eigenvalues of a part of the same matrix $H$
that fixes the poles, and the two cannot be placed independently. Chains damped only
at the far end (FE), which correspond to a truncated chain mapping~\cite{chin2010}
with a one-site closure, converge slowest.

Figure~\ref{fig:ex3}(d) shows the error of FD versus the constraint lower bound $\gamma_{\min}$
of the damping rate.
As $\gamma_{\min}\to0$ it approaches that of U with the same $n$, but it increases as
$\gamma_{\min}$ grows. The obstruction to damping all modes discussed in
Sec.~\ref{sec:positive}, the real zeros, thus appears not as a lower bound on the
error, but as a trade-off between the error and the smallest damping rate.

The finding that the best end-coupled chain is damped at a single site presumably reflects the target:
a spectral density that vanishes at negative frequencies does not call for the nonreal zeros
that several damped sites would provide (Sec.~\ref{sec:endchain}).

\section{Conclusion}
\label{sec:discussion}

In this paper, we have described coupled Lindblad pseudomode networks 
that reproduce a given bath correlation function with the smallest number of modes.
Up to a unitary transformation of the modes, these networks are
in one-to-one correspondence with the channel decompositions
of the spectral polynomial $\Pi(\omega)$ (numerator of the spectral density).
The corresponding channel matrices form a convex set whose dimension is determined by the nonreal zeros of $\Pi(z)$ (Theorem~\ref{thm:real}).
The other zeros constrain where the dissipation can be placed: zeros at infinity
keep it away from the system, real zeros prevent it from covering all modes,
and without either a nearest-neighbor chain with damping on
every site exists (Theorem~\ref{thm:place}).
Even when all modes can be damped, the distance of the spectral zeros
from the real axis and the high-frequency tail of the spectral density
impose upper bounds on the smallest damping rate.
When the coupling to the system and the dissipation are both local, the chain is
fixed by the BCF, and only a family of codimension $n-1$ can be represented
(Theorem~\ref{thm:endchain}).
The zeros of $\Pi(z)$ thus govern both the freedom in choosing the network geometry and the constraints on the placement of dissipation.

These results bear on how pseudomodes are fitted and simulated.
Fits are often done within a fixed geometry:
nearest-neighbor chains damped on every site~\cite{mascherpa2020},
end-coupled chains with site-local dissipation, or
truncated chain mappings~\cite{chin2010} closed by a single damped site.
These require, respectively, that $\Pi(z)$ have no real zeros and full degree, that
$F(z)$ lie in a family of codimension $n-1$, and that $\Pi(z)$ have no finite zeros;
Example~3 shows the cost for a bath at zero temperature.
Alternatively, one can fit with only the non-negativity of the spectral density imposed,
use the zeros of the fitted $\Pi(z)$ to identify constraints on the network geometry,
and select a realization in $\mathcal G(\Pi)$ by semidefinite programming,
as in Example~2.
For tensor-network simulations~\cite{dorda2017,somoza2019,lacroix2026}, every
minimal realization can be brought to a band matrix of half bandwidth at most
$1+\rank\Gamma\leq d+2$ (Sec.~\ref{sec:endchain}).
The realizations of one BCF also differ in how strongly they excite the auxiliary
modes, which the ordering $P_{\min}\leq P\leq P_{\max}$ quantifies;
its effect on the truncation of the auxiliary Hilbert space will be studied separately.

Some of our results are pseudomode versions of results of passive network
synthesis, as noted where they appear.
Our focus is on the constraints shared by all minimal realizations of a given BCF, particularly on where dissipation can be placed relative to the system.

Several extensions remain. With multiple coupling operators, $F(z)$ and $\Pi(\omega)$
become matrix valued.
An interesting question is how the correspondence between realizations
and channel decompositions, as well as the dimension count
in Theorem~\ref{thm:real}, extends to matrix-valued spectral polynomials.
At finite temperature our results apply unchanged to the fitted
$C(t)$~\cite{tamascelli2019}.
Even when the thermal target is strictly positive at all real frequencies,
the fitted $\Pi(z)$ may have real zeros where the target is exponentially small
(Sec.~\ref{sec:positive}).
In such cases, the obstruction of Theorem~\ref{thm:place}(b) and (c) concerns the fit rather than the bath.
Finally, the codimension $n-1$ of end-coupled chains results from requiring site-local
dissipation: dissipation shared by neighboring sites admits $\im\tau_j\neq0$ as long as
$\Gamma\geq0$ (Sec.~\ref{sec:endchain}), and quasi-Lindblad pseudomodes~\cite{park2024},
which relax $\Gamma\geq0$, admit it without this restriction. Whether the other constraints
have counterparts for quasi-Lindblad pseudomodes is open.

\begin{acknowledgments}
  This work was supported by JST CREST Grant No. JPMJCR25I3.
\end{acknowledgments}

\appendix

\section{Proofs for Sec.~\ref{sec:setup}}
\label{app:setup}

\subsection{Existence of a physical realization}

We prove fact (i): a strictly proper rational function $F(z)\not\equiv0$ of degree
$n$ that is analytic with $\im F(z)\geq0$ in the upper half plane has a physical
realization, and the minimal number of modes is $n$.

First, we show that at least $n$ modes are needed.
Indeed, in any physical realization with $m$ modes, 
the denominator of $F(z)$ divides $\det(K-zI)$,
so that it has at most $m$ poles; hence $m\geq n$.

Next, we show that a physical realization with $n$ modes exists.
Without the requirement of a physical realization,
there are an $n\times n$ matrix $A$ and vectors $\bm b,\bm c\in\mathbb C^n$
with $F(z)=\bm c^\dagger(A-zI)^{-1}\bm b$~\cite{brockett1970}; in general
$\bm b\neq\bm c$, and $(\ii/2)(A-A^\dagger)$ need not be positive semidefinite.
Applying the positive-real lemma~\cite{anderson1967,alpay2011}
to $-\ii F(\ii s)$ in the right half plane of $s$ gives a Hermitian
matrix $P$ satisfying
$P>0$, $P\bm b=\bm c$, and $(\ii/2)\bigl(PA-A^\dagger P\bigr)\geq0$.
This is the condition~\eqref{eq:kyp}, except that the reference $(A,\bm b,\bm c)$ need
not be a physical realization. With $X=P^{1/2}$, $K=XAX^{-1}$, and $\bm g=X\bm b$,
we have $\bm c^\dagger=\bm b^\dagger P=\bm g^\dagger X$, hence
$F(z)=\bm c^\dagger(A-zI)^{-1}\bm b=\bm g^\dagger(K-zI)^{-1}\bm g$,
and the dissipation part of $K$ is
\begin{equation}
  \Gamma=\frac{\ii}{2}\bigl(K-K^\dagger\bigr)
  =(X^{-1})^{\dagger}\,\frac{\ii}{2}\bigl(PA-A^\dagger P\bigr)\,X^{-1}\geq0 .
\end{equation}
Thus $(K,\bm g)$ is a physical realization with $n$ modes.

\subsection{Poles on the real axis}

We prove fact (ii) in the following form.
Let $(K,\bm g)$ be a minimal physical realization of $F(z)$ of degree $n$,
let $V$ be the span of the eigenvectors of $K$ with real eigenvalues, and let
$p=\dim V$. Then $(K,\bm g)$ is unitarily equivalent to the direct sum of $p$
undamped modes on $V$ and a minimal realization of $F_{\mathrm{st}}(z)$ on $V^\perp$
(orthogonal complement of $V$), and the poles on the real axis are simple.

If $K\bm x=\omega\bm x$ with $\omega\in\mathbb R$, then
$\bm x^\dagger\Gamma\bm x=0$ and hence $\Gamma\bm x=0$ because $\Gamma\geq0$.
Thus $H\bm x=\omega\bm x$. Since $H$ and $\Gamma$ are Hermitian, both $V$ and $V^\perp$
are invariant under them. 
Therefore, $K=H_V\oplus K_\perp$ on $V\oplus V^\perp$, where $H_V$ and $K_\perp$ are the restrictions of $H$ and $K$ to $V$ and $V^\perp$, respectively.
By construction, $K_\perp$ has no real eigenvalues.

Let $\{\bm v_j\}_{j=1}^p$ be an orthonormal eigenbasis of
$H_V$ with eigenvalues $\omega_j$, and let $\bm g_\perp$
be the projection of $\bm g$ onto $V^\perp$.
Then
\begin{align}
  F(z)&=F_{\mathrm{st}}(z)
  +\sum_{j=1}^p\frac{|\bm v_j^\dagger\bm g|^2}{\omega_j-z},
  \notag\\
  F_{\mathrm{st}}(z)&=
  \bm g_\perp^\dagger(K_\perp-zI)^{-1}\bm g_\perp .
\end{align}
The function $F_{\mathrm{st}}(z)$ is a stable rational Herglotz function
of degree at most $n-p$, and the sum has at most $p$ distinct poles.
Since $F(z)$ has degree $n$, both bounds must be attained.
Hence $(K_\perp,\bm g_\perp)$ is minimal, these $\omega_j$ are distinct simple poles,
and $w_j=|\bm v_j^\dagger\bm g|^2>0$.
Choosing the phases of $\bm v_j$ so that $\bm v_j^\dagger\bm g=\sqrt{w_j}$
gives the desired direct sum. \qed

\section{Proofs for Sec.~\ref{sec:real}}
\label{app:real}

\subsection{Invertibility of $W$}
\label{app:invW}

Let $\bm x \in \mathbb C^n$ be a vector satisfying $\bm x^\dagger W=0$.
By Eq.~\eqref{eq:W}, $\bm x^\dagger R(z)\bm g=0$.
Expanding for sufficiently large $|z|$
\begin{equation}
  R(z)\bm g=-\sum_{j=0}^\infty
  \frac{K^j\bm g}{z^{j+1}}
\end{equation}
gives $\bm x^\dagger K^j\bm g=0$ for all $j\geq0$.
For any minimal realization, the vectors $K^j\bm g$ span $\mathbb C^n$,
so $\bm x=0$ and $W$ is therefore invertible.
Moreover, since $D(z)$ is monic of degree $n$, the same expansion
shows that the last column of $W$ is $-\bm g$.

\subsection{Proof of Theorem~\ref{thm:real}(a)}

The proof has two steps. We first show that the minimal physical realizations, up to
a unitary transformation of the modes, correspond one to one to the matrices $P$ that
satisfy Eq.~\eqref{eq:kyp}, and then that $P\mapsto G(P)$ is a bijection from the set of
these $P$ onto $\mathcal G(\Pi)$.

Let $(K,\bm g)$ and $(K',\bm g')$ be two minimal physical realizations of $F(z)$.
By the uniqueness of minimal realizations up to similarity~\cite{brockett1970},
there is a unique invertible matrix $X$ such that
$K'=XKX^{-1}$, $\bm g'=X\bm g$, and $\bm g'^\dagger=\bm g^\dagger X^{-1}$.
The last two relations give
$\bm g=X^\dagger X\bm g$, i.e., $P\bm g=\bm g$ for $P=X^\dagger X$.
Multiplying $\Gamma'=(\ii/2)(K'-K'^\dagger)$ by $X^\dagger$ from the left and by
$X$ from the right gives
\begin{equation}
  X^\dagger\Gamma'X=\frac{\ii}{2}\bigl(PK-K^\dagger P\bigr)=Q(P),
  \label{eq:XGX}
\end{equation}
so that $\Gamma'\geq0$ implies $Q(P)\geq0$, and $P$ satisfies Eq.~\eqref{eq:kyp}.
Conversely, given $P$ satisfying Eq.~\eqref{eq:kyp} and a unitary $U$, let
$X=UP^{1/2}$, $K'=XKX^{-1}$, and $\bm g'=X\bm g$. Since $X^\dagger=PX^{-1}$ and
$P\bm g=\bm g$, we have $\bm g'^\dagger=\bm g^\dagger X^{-1}$, so that
$\bm g'^\dagger(K'-zI)^{-1}\bm g'=F(z)$; and we have $\Gamma'=(X^{-1})^{\dagger}Q(P)X^{-1}\geq0$
by Eq.~\eqref{eq:XGX}, so that $(K',\bm g')$ is a physical realization.
By the polar decomposition $X=UP^{1/2}$,
two invertible matrices $X_1$ and $X_2$ yield the same $P$
if and only if $X_2=UX_1$ for some unitary $U$.
Thus $P$ parametrizes the minimal physical realizations up to unitary transformations of the modes.

Next, we examine the map $P\mapsto G(P)$.
For Hermitian $P$, $G(P)=W^\dagger Q(P)W$ is the matrix of Eq.~\eqref{eq:GP}. We show:
(i) if $P\bm g=\bm g$, $G(P)$ satisfies Eq.~\eqref{eq:gram};
(ii) if $P$ satisfies Eq.~\eqref{eq:kyp}, $G(P)$ is the channel matrix of the
realization defined by $P$, so that $G(P)\in\mathcal G(\Pi)$ and
$\rank\Gamma'=\rank G(P)$ for that realization;
(iii) the map $P\mapsto G(P)$ is injective; and
(iv) for any $G\in\mathcal G(\Pi)$ there is a $P$ that satisfies
Eq.~\eqref{eq:kyp} and $G(P)=G$.

(i) Let $\bm x=R(\omega)\bm g$ for real $\omega$.
Since $K\bm x=\omega\bm x+\bm g$ and $P\bm g=\bm g$, we have
$\bm x^\dagger Q(P)\bm x=-\im(\bm x^\dagger PK\bm x)=-\im(\bm x^\dagger\bm g)=\im F(\omega)$.
Multiplying by $|D(\omega)|^2$ and using Eq.~\eqref{eq:W} gives
$\bm m(\omega)^\dagger G(P)\bm m(\omega)=\Pi(\omega)$.

(ii) Let $P$ satisfy Eq.~\eqref{eq:kyp}. The realization
$(K',\bm g')=(XKX^{-1},X\bm g)$ defined by $P=X^\dagger X$ satisfies
$D(z)(K'-zI)^{-1}\bm g'=X\,D(z)R(z)\bm g$, so that it has $W'=XW$ in place of $W$ in
Eq.~\eqref{eq:W}, and by Eq.~\eqref{eq:XGX} its channel matrix is
$W'^\dagger\Gamma'W'=W^\dagger X^\dagger\Gamma'XW=G(P)$. Since the channel matrix of a
physical realization belongs to $\mathcal G(\Pi)$ (Sec.~\ref{sec:channels}),
$G(P)\in\mathcal G(\Pi)$. Since $W'$ is invertible, $\rank\Gamma'=\rank G(P)$; this is
the last statement of Theorem~\ref{thm:real}(a).

(iii) The eigenvalues of $K$ lie in the open lower and those of $K^\dagger$ in the open
upper half plane, so $Q(P)=0$, i.e., $PK-K^\dagger P=0$, implies $P=0$.
Therefore $P\mapsto Q(P)$ is injective.
Since $W$ is invertible, $P\mapsto G(P)=W^\dagger Q(P)W$ is also injective.

(iv) Let $\mathcal V$ be the set of Hermitian matrices $\Delta$ with $\Delta\bm g=0$, and
$\mathcal E$ the set of Hermitian matrices $E$ with
$\bm m(\omega)^\dagger E\,\bm m(\omega)=0$ for all real $\omega$. Both are real vector spaces. In an orthonormal basis
whose first vector is along $\bm g$, the first row and column of $\Delta$ vanish and
the remaining block is arbitrary, so $\mathcal V$ has dimension $(n-1)^2$. The conditions that the $2n-1$
coefficients of $\bm m(\omega)^\dagger E\,\bm m(\omega)$ vanish are real and independent, so $\mathcal E$ also has dimension
$n^2-(2n-1)=(n-1)^2$. By (i), $G(\Delta)=G(I+\Delta)-G(I)\in\mathcal E$ for
$\Delta\in\mathcal V$. By (iii), $\Delta\mapsto G(\Delta)$ is injective, so its image is
all of $\mathcal E$. If $G\in\mathcal G(\Pi)$, then $G-G(I)\in\mathcal E$, so there is a
$\Delta\in\mathcal V$ with $G(\Delta)=G-G(I)$. Then $P=I+\Delta$ satisfies $P\bm g=\bm g$
and $G(P)=G$, and $G\geq 0$ gives $Q(P)=(W^{-1})^{\dagger}GW^{-1}\geq 0$.

It remains to show $P>0$. For any $\bm x\in\mathbb C^n$ let
$\bm y(t)=e^{-\ii Kt}\bm x$. Then
\begin{equation}
  \frac{\dd}{\dd t}\,\bm y(t)^\dagger P\bm y(t)=-2\,\bm y(t)^\dagger Q(P)\bm y(t)\leq 0 .
  \label{eq:decay}
\end{equation}
Since the eigenvalues of $K$ lie in the open lower half plane, $\bm y(t)\to 0$ as
$t\to\infty$. Hence $\bm y(t)^\dagger P\bm y(t)\geq 0$ for all $t\geq 0$, and in particular
$\bm x^\dagger P\bm x\geq 0$ at $t=0$. Since $\bm x$ is arbitrary, $P\geq 0$.
Now let $\bm x^\dagger P\bm x=0$. Then $\bm y(t)^\dagger P\bm y(t)=0$ for all $t\geq 0$, and
$P\geq 0$ gives $P\bm y(t)=0$. Hence
$\bm g^\dagger e^{-\ii Kt}\bm x=\bm g^\dagger P\bm y(t)=0$, and repeated differentiation at
$t=0$ gives $\bm g^\dagger K^j\bm x=0$ for all $j\geq 0$, i.e., $\bm x$ is orthogonal to all
$(K^\dagger)^j\bm g$. In a minimal realization these vectors span $\mathbb C^n$, so
$\bm x=0$. Hence $P>0$.

Thus $P$ satisfies Eq.~\eqref{eq:kyp} and $G(P)=G$. \qed

Moreover, integrating Eq.~\eqref{eq:decay} gives
\begin{equation}
  \bm x_0^\dagger P\bm x_0=2\int_0^\infty\bm y(t)^\dagger Q(P)\,\bm y(t)\,\dd t,
  \qquad \bm y(t)=e^{-\ii Kt}\bm x_0 .
  \label{eq:emissionP}
\end{equation}
The right-hand side is the total number of excitations emitted into all channels during relaxation from the initial mode amplitudes $X\bm x_0$.

\subsection{Proof of Theorem~\ref{thm:real}(b)}

We first derive the conditions on the amplitudes and reduce $\mathcal G(\Pi)$ to the case
without real zeros. We then determine its dimension and the ranks of its points.

The leading coefficient of $\sum_\mu|u_\mu(\omega)|^2$ is a sum of
non-negative numbers, so $\deg u_\mu\leq n-1-k$.
At a real zero $\omega_0$, $\sum_\mu|u_\mu(\omega_0)|^2=0$ forces every
$u_\mu(\omega)$ to be divisible by $\omega-\omega_0$.
Let $\varrho(\omega)$ be the real monic polynomial of degree $r$ whose zeros are the
real zeros of $\Pi(\omega)$, each with half its multiplicity, and write
$\Pi(\omega)=\varrho(\omega)^2\Pi_{\mathrm{red}}(\omega)$.
Then every $u_\mu(z)$ is divisible by $\varrho(z)$, i.e., each real zero
of $\Pi(z)$ is a zero of every amplitude $u_\mu(z)$ with at least half its multiplicity.

We can therefore write $u_\mu(z)=\varrho(z)v_\mu(z)$ with $\deg v_\mu\leq d$.
Hence $\mathcal G(\Pi)$ corresponds one to one to the set
$\mathcal G_d(\Pi_{\mathrm{red}})$ of decompositions
$\Pi_{\mathrm{red}}(\omega)=\sum_\mu|v_\mu(\omega)|^2$ with amplitudes of degree at
most $d$, i.e., to the set of $(d+1)\times(d+1)$ matrices $G_{\mathrm{red}}\geq 0$
with
$\Pi_{\mathrm{red}}(\omega)=\bm m_d(\omega)^\dagger G_{\mathrm{red}}\,\bm m_d(\omega)$,
where $\bm m_d(z)=(1,z,\dots,z^d)^\T$. The correspondence is the linear map
$G_{\mathrm{red}}\mapsto G=S^\dagger G_{\mathrm{red}}S$, where the matrix $S$ is
defined by $\varrho(z)\,\bm m_d(z)=S\,\bm m(z)$. The polynomials $\varrho(z)z^j$
($j=0,\dots,d$) are linearly independent, so $S$ has rank $d+1$ and
$\rank G=\rank G_{\mathrm{red}}$.

To determine the dimension of $\mathcal G_d(\Pi_{\mathrm{red}})$,
we investigate the dimension of $\mathcal E_d$, 
the set of $(d+1)\times(d+1)$ Hermitian matrices $E$
with $\bm m_d(\omega)^\dagger E\,\bm m_d(\omega)=0$ for all real $\omega$.
The difference of two elements of $\mathcal G_d(\Pi_{\mathrm{red}})$ belongs to $\mathcal E_d$.
A Hermitian matrix has $(d+1)^2$ real parameters, and the conditions that the $2d+1$
coefficients of $\bm m_d(\omega)^\dagger E\,\bm m_d(\omega)$ vanish are independent, so
$\mathcal E_d$ is a real vector space of dimension $(d+1)^2-(2d+1)=d^2$.

We next show that $\mathcal G_d(\Pi_{\mathrm{red}})$ has a positive definite element $G_+$.
$\Pi_{\mathrm{red}}(\omega)$ has no real zeros and exact degree $2d$, so
$\Pi_{\mathrm{red}}(\omega)\geq c\sum_{j=0}^d\omega^{2j}$ for some $c>0$.
The difference $\Pi_{\mathrm{red}}(\omega)-c\sum_j\omega^{2j}$ is a non-negative
polynomial and can be written as $|u_0(\omega)|^2$ with a polynomial
$u_0(\omega)=\bm a^\T\bm m_d(\omega)$ of degree at most $d$.
Hence $G_+=\bm a^*\bm a^\T+cI>0$ satisfies
$\bm m_d(\omega)^\dagger G_+\bm m_d(\omega)=\Pi_{\mathrm{red}}(\omega)$.

For any $E\in\mathcal E_d$, $G_+\pm\varepsilon E>0$ if $\varepsilon>0$ is small enough,
so $G_+\pm\varepsilon E\in\mathcal G_d(\Pi_{\mathrm{red}})$.
This implies that from $G_+$ one can move in every
direction of $\mathcal E_d$. Hence $\mathcal G_d(\Pi_{\mathrm{red}})$ and the corresponding
$\mathcal G(\Pi)$ have dimension $d^2$.

Finally, we prove the statement on the rank.
By Theorem~\ref{thm:real}(a) and $\rank G=\rank G_{\mathrm{red}}$,
$\rank\Gamma=\rank G_{\mathrm{red}}\leq d+1$,
and equality means $G_{\mathrm{red}}>0$.
The correspondence between $G$ and $G_{\mathrm{red}}$ is linear and maps boundary points to
boundary points, so it remains to show that $G_{\mathrm{red}}$ lies off the boundary of
$\mathcal G_d(\Pi_{\mathrm{red}})$ if and only if $G_{\mathrm{red}}>0$.
If $G_{\mathrm{red}}>0$, one can move from it in every direction of $\mathcal E_d$, as from
$G_+$, so it is not on the boundary.
Conversely, if $G_{\mathrm{red}}$ is not on the boundary, one can move from it slightly in the
direction away from $G_+$: for some $\varepsilon>0$,
$G'=G_{\mathrm{red}}+\varepsilon(G_{\mathrm{red}}-G_+)\in\mathcal G_d(\Pi_{\mathrm{red}})$.
Since $G'\geq0$ and $G_+>0$,
$G_{\mathrm{red}}=(G'+\varepsilon G_+)/(1+\varepsilon)>0$.
\qed

\subsection{Proof of Theorem~\ref{thm:real}(c)}
\label{app:extreme}

We first show the correspondence between single-jump realizations and factorizations and
count them. We then give a criterion for extreme points, from which it follows that the
single-jump realizations are extreme points and that the rank of an extreme point is bounded.
Finally we show that extreme points of rank 2 exist for every $d\geq2$.

By Theorem~\ref{thm:real}(a), the single-jump realizations correspond one to one to the points $G$ of
$\mathcal G(\Pi)$ of rank one. A matrix $G\geq0$ of rank one can be written as
$G_{jk}=u_j^*u_k$, where $u(z)=\sum_ju_jz^j$ is fixed up to a constant phase.
Since $\bm m(\omega)^\dagger G\,\bm m(\omega)=|u(\omega)|^2$, $G\in\mathcal G(\Pi)$ is
equivalent to $\Pi(\omega)=|u(\omega)|^2$. The single-jump realizations therefore correspond
one to one to these factorizations up to a constant phase.

We now count the factorizations. By Theorem~\ref{thm:real}(b),
$u(z)=\varrho(z)\,u_{\mathrm{red}}(z)$, and
$\Pi_{\mathrm{red}}(z)=u_{\mathrm{red}}(z)\,u_{\mathrm{red}}(z^*)^*$
for all $z$.
Let $\{\zeta_i,\zeta_i^*\}$ be the distinct pairs of zeros of $\Pi_{\mathrm{red}}(z)$, and let
$a_i$ be the multiplicity of $\zeta_i$. Since $\Pi_{\mathrm{red}}(z)$ has real coefficients,
$\zeta_i^*$ also has multiplicity $a_i$, and $\sum_ia_i=d$.
If $\zeta_i$ and $\zeta_i^*$ are zeros of $u_{\mathrm{red}}(z)$ of multiplicities $p_i$ and
$q_i$, the equation above means $p_i+q_i=a_i$. Hence there are $a_i+1$ choices
of $p_i$, and choosing $p_i$ for every $i$ fixes $u_{\mathrm{red}}(z)$ up to a constant phase.
The number of factorizations is $\prod_i(a_i+1)$.
Since $a_i+1\leq 2^{a_i}$, with equality only for $a_i=1$, this
number is at most $2^d$, with equality if and only if all nonreal zeros are simple.

Next, we turn to the extreme points.
By the correspondence shown in the proof of Theorem~\ref{thm:real}(b), the extreme points of
$\mathcal G(\Pi)$ correspond to
those of $\mathcal G_d(\Pi_{\mathrm{red}})$, with the same rank. For the latter we show the
following criterion.

\begin{lemma}
\label{lem:extreme}
Let $u_1(z),\dots,u_\nu(z)$ be linearly independent, and let $G_{\mathrm{red}}$ be the matrix
of rank $\nu$ that corresponds to the decomposition
$\Pi_{\mathrm{red}}(\omega)=\sum_{i=1}^\nu|u_i(\omega)|^2$. Then $G_{\mathrm{red}}$ is an
extreme point of $\mathcal G_d(\Pi_{\mathrm{red}})$ if and only if $c=0$ is the only
$\nu\times\nu$ Hermitian matrix $c=(c_{ij})$ with
\begin{equation}
  \sum_{i,j=1}^\nu c_{ij}\,u_i(\omega)^*\,u_j(\omega)=0
  \label{eq:extremecond}
\end{equation}
for all real $\omega$.
\end{lemma}

\begin{proof}
Write $u_i(z)=\bm b_i^\dagger\bm m_d(z)$ and $B=[\bm b_1,\dots,\bm b_\nu]$, so that
$G_{\mathrm{red}}=\sum_i\bm b_i\bm b_i^\dagger=BB^\dagger$. Since the $u_i(z)$ are linearly
independent, so are the columns of $B$. For a Hermitian matrix $c$ let $E=BcB^\dagger$. Then
\begin{equation}
  \bm m_d(\omega)^\dagger E\,\bm m_d(\omega)=\sum_{i,j}c_{ij}\,u_i(\omega)^*\,u_j(\omega) ,
  \label{eq:EBcB}
\end{equation}
and $E=0$ only if $c=0$.

Suppose that some $c\neq0$ satisfies Eq.~\eqref{eq:extremecond}. By Eq.~\eqref{eq:EBcB},
$\bm m_d(\omega)^\dagger E\,\bm m_d(\omega)=0$. Moreover,
$G_{\mathrm{red}}\pm\varepsilon E=B(I\pm\varepsilon c)B^\dagger\geq0$ if $\varepsilon>0$ is
small enough. Hence $G_{\mathrm{red}}\pm\varepsilon E$ are two distinct points of
$\mathcal G_d(\Pi_{\mathrm{red}})$. Since $G_{\mathrm{red}}$ is their midpoint, it is not an
extreme point.

Conversely, suppose that $G_{\mathrm{red}}$ is not an extreme point. It is then the midpoint of
two distinct points of $\mathcal G_d(\Pi_{\mathrm{red}})$,
which can be written as $G_{\mathrm{red}}\pm E$ with a Hermitian matrix $E\neq0$.
If $B^\dagger\bm v=0$, then $G_{\mathrm{red}}\bm v=0$ and
$\bm v^\dagger(G_{\mathrm{red}}\pm E)\bm v=\pm\bm v^\dagger E\bm v$. The left-hand side is
non-negative for both signs, so $\bm v^\dagger E\bm v=0$. Then
$\bm v^\dagger(G_{\mathrm{red}}+E)\bm v=0$, and $G_{\mathrm{red}}+E\geq0$ gives
$(G_{\mathrm{red}}+E)\bm v=0$, i.e., $E\bm v=0$.
Thus $\ker B^\dagger\subseteq\ker E$.
Since $E$ is Hermitian and $BB^+$ is the orthogonal
projection onto the range of $B$, where
$B^+=(B^\dagger B)^{-1}B^\dagger$, we have
$E=BB^+E\,BB^+=B\,c\,B^\dagger$ with $c=B^+E\,(B^+)^\dagger\neq0$.
Since $G_{\mathrm{red}}$ and $G_{\mathrm{red}}+E$ both belong to
$\mathcal G_d(\Pi_{\mathrm{red}})$,
$\bm m_d(\omega)^\dagger E\,\bm m_d(\omega)=0$.
By Eq.~\eqref{eq:EBcB}, this $c$ satisfies Eq.~\eqref{eq:extremecond}.
\end{proof}

The number $\nu$ in Lemma~\ref{lem:extreme} is the number of terms of the decomposition and also
the rank of the corresponding point. A single-jump realization corresponds to
$\Pi_{\mathrm{red}}(\omega)=|u_1(\omega)|^2$, so $\nu=1$. Equation~\eqref{eq:extremecond} then
reads $c_{11}|u_1(\omega)|^2=0$, which holds only for $c_{11}=0$. Hence all single-jump
realizations are extreme points.

Now consider an extreme point of rank $\nu$. The left-hand side of
Eq.~\eqref{eq:extremecond} is a polynomial of degree at most $2d$ with real coefficients, so the
equation amounts to $2d+1$ real linear equations for $c$. Since $c$ has $\nu^2$ real parameters
and $c=0$ is the only solution, $\nu^2\leq 2d+1$.
For $d=1$ this gives $\nu=1$: the single-jump realizations are the only extreme points.
In this case $\mathcal G(\Pi)$ is a one-dimensional bounded closed convex set, i.e., a segment.

Finally, we show that there are extreme points of rank 2 for $d\geq2$.
First let $d=2$. $\mathcal G_2(\Pi_{\mathrm{red}})$ is a four-dimensional bounded closed
convex set (it is bounded and closed for the reason given for $\mathcal G(\Pi)$ in
Sec.~\ref{sec:thm1}) and is therefore the convex hull of its extreme points. By the
count above, at most $2^2=4$ of them have rank one. The convex hull of at most four
points has dimension at most three, so these cannot be all the extreme points.
Hence there is an extreme point of rank $\nu\geq2$, and $\nu^2\leq2d+1=5$ gives $\nu=2$.

As an example, consider $\Pi(\omega)=\omega^4+\omega^2+1$.
The channel decomposition with $u_1(\omega)=\omega^2$ and $u_2(\omega)=1+\ii\omega$
is an extreme point of rank 2.
Indeed, with $c_{12}=a+\ii b$, Eq.~\eqref{eq:extremecond} becomes
$c_{11}\omega^4-2b\,\omega^3+(c_{22}+2a)\,\omega^2+c_{22}=0$.
This holds for all real $\omega$ only if every coefficient vanishes, so
$c_{11}=b=c_{22}=a=0$, i.e., $c=0$.

For $d>2$ an extreme point of rank 2 can be constructed from the case $d=2$.
Take one zero from each of $d-2$ of the $d$ pairs of zeros of $\Pi_{\mathrm{red}}(z)$,
counted with multiplicity, and let $\Omega(z)$ be the monic polynomial with these zeros. Then
$\Pi_{\mathrm{red}}(\omega)=|\Omega(\omega)|^2\,\Pi_2(\omega)$, where $\Pi_2(\omega)$ has
degree four and no real zeros. By the case $d=2$ it has an extreme decomposition
$\Pi_2(\omega)=|v_1(\omega)|^2+|v_2(\omega)|^2$ of rank 2.
With $u_i(z)=\Omega(z)\,v_i(z)$, the left-hand side of Eq.~\eqref{eq:extremecond} is
$|\Omega(\omega)|^2$ times that for $v_i(z)$. Since $|\Omega(\omega)|^2>0$, the condition of
Lemma~\ref{lem:extreme} is unchanged, and $(u_1,u_2)$ gives an extreme point of rank 2 for
$\Pi_{\mathrm{red}}(\omega)$.
\qed

\subsection{Single-jump realizations as one-end-damped chains}
\label{app:onejump}

We show two of the statements about single-jump realizations in Sec.~\ref{sec:structure}.
First, a single-jump realization takes the form of a one-end-damped chain in a suitable
basis. Second, replacing $\bm g$ by $\bm g^*$ leaves $F(z)$ unchanged and reflects all zeros
of $u(z)$ across the real axis.

We begin with the first statement.
Let $\Gamma=\gamma\bm\chi\bm\chi^\dagger$ with $\|\bm\chi\|=1$.
Suppose that $\bm\chi,H\bm\chi,\dots,H^{n-1}\bm\chi$ do not span $\mathbb C^n$. The orthogonal
complement of their span is invariant under $H$, and $\Gamma$ vanishes on it, so that $K=H$
there. Hence $K$ has a real eigenvalue, which is impossible because the eigenvalues of $K$ are
the poles of the stable function $F(z)$. The vectors
$\bm\chi,H\bm\chi,\dots,H^{n-1}\bm\chi$ are therefore linearly independent.
In the orthonormal basis obtained by orthogonalizing them in this order, $H$ is tridiagonal
(Lanczos algorithm), and the couplings $t_j$ can be made positive by choosing the phases of
the basis vectors.
Thus $H$ is a real Jacobi matrix and $\bm\chi=\bm e_1$,
which implies that this basis yields a one-end-damped chain.

We turn to the second statement.
In the one-end-damped basis, $K^\T=K$, so $R(z)^\T=R(z)$, and transposing $\bm g^\dagger R(z)\bm g$ gives
$F(z)=\bm g^\dagger R(z)\bm g=(\bm g^*)^\dagger R(z)\,\bm g^*$.
Replacing $\bm g$ by $\bm g^*$ thus leaves $F(z)$ unchanged.
Moreover, Eq.~\eqref{eq:transmission} gives
$u(z)=-\sqrt\gamma\,\bm e_1^\dagger\adj(zI-K)\,\bm g$. The $j$th entry of
$\bm e_1^\dagger\adj(zI-K)$ is, up to a sign, the determinant of the
matrix obtained from $zI-K$ by removing the $j$th row and the first column.
This matrix does not contain the $(1,1)$ entry, where the only nonreal entry of $K$ appears.
Hence $u(z)=\sum_jc_j(z)g_j$ with real polynomials $c_j(z)$.
Therefore, replacing $\bm g$ by $\bm g^*$
turns $u(z)$ into $u(z^*)^*$ and takes all zeros to their complex conjugates.

In the notation of the Supplemental Material of Ref.~\cite{mullerstrunz2026},
the spectral factor in Eq.~\eqref{eq:msfactor} is
$v(z)=-\ii\tilde{\bm g}^\dagger(Z-zI)^{-1}\bm c$, where $Z=\diag(z_1,\dots,z_n)$.
Since $K=VZV^{-1}$, $\bm g=(V^{-1})^\dagger\tilde{\bm g}$, and
$V\bm c\propto\bm e_1$ in the one-end-damped basis,
$v(z)\propto\bm g^\dagger R(z)\bm e_1$.
Since $R(z)^\T=R(z)$ gives $\bm g^\dagger R(z)\bm e_1=\bm e_1^\dagger R(z)\bm g^*$,
the zeros of $v(z)$ are the complex conjugates of those of $u(z)$.
This is used in Sec.~\ref{sec:previous} to identify their construction with $P_{\min}$.

\subsection{Proof of Eq.~\eqref{eq:extremal}}
\label{app:extremal}

Let $P$ satisfy Eq.~\eqref{eq:kyp}, and let $P_1$ be $P_{\min}$ or $P_{\max}$. We write
$Q(P_1)=\bm q\bm q^\dagger$, $u(z)=\bm q^\dagger W\bm m(z)$, and $\Delta=P-P_1$.
Then $\Delta\bm g=0$.

First, we consider the case in which $\deg\Pi=2(n-1)$ and all zeros of $\Pi(z)$ are simple and nonreal.
Then $u(z)$ has $n-1$ distinct zeros $\zeta_i$.
Let $\bm y(t)=\sum_{i=1}^{n-1}a_i\,e^{-\ii\zeta_it}\,\bm w_i$
with arbitrary coefficients $a_i$ and $\bm w_i=W\bm m(\zeta_i)$.
Then $\bm q^\dagger\bm y(t)=0$ because $\bm q^\dagger\bm w_i=u(\zeta_i)=0$,
and $\dot{\bm y}(t)+\ii K\bm y(t)$ is proportional to $\bm g$
because $(K-\zeta_iI)\bm w_i=D(\zeta_i)\bm g$ [Eq.~\eqref{eq:W}].
Since $\Delta\bm g=0$, the term proportional to $\bm g$ drops out, and
the same calculation as for Eq.~\eqref{eq:decay} gives
\begin{align}
  \frac{\dd}{\dd t}\,\bm y(t)^\dagger\Delta\bm y(t)
  &=-2\,\bm y(t)^\dagger\bigl[Q(P)-\bm q\bm q^\dagger\bigr]\bm y(t)\notag\\
  &=-2\,\bm y(t)^\dagger Q(P)\,\bm y(t)\leq 0 .
\end{align}

If $P_1=P_{\min}$, then $\im\zeta_i<0$ and $\bm y(t)\to 0$ as $t\to\infty$, so
$\bm y(0)^\dagger\Delta\bm y(0)\geq 0$.
If $P_1=P_{\max}$, then $\im\zeta_i>0$ and $\bm y(t)\to 0$ as $t\to-\infty$, so
$\bm y(0)^\dagger\Delta\bm y(0)\leq 0$.

Since the $\zeta_i$ are distinct, $W$ is invertible, and the last column of $W$ is $-\bm g$,
the vectors $\bm w_1,\dots,\bm w_{n-1},\bm g$ are linearly independent.
Hence any $\bm x_0$ can be written as $\bm x_0=\bm y(0)+b\,\bm g$ with suitable
coefficients $a_i$ and $b$. Since $\Delta\bm g=0$,
$\bm x_0^\dagger\Delta\bm x_0=\bm y(0)^\dagger\Delta\bm y(0)$, and
Eq.~\eqref{eq:extremal} follows.

Next, we consider the general case.
We reduce this case to the above one by a small change of $\Pi(\omega)$.
For $\varepsilon>0$ let
$\Pi_\varepsilon(\omega)=\Pi(\omega)+\varepsilon\,\bm m(\omega)^\dagger\bm m(\omega)$.
It has degree $2(n-1)$ and no real zeros, and its zeros are simple for all but finitely
many $\varepsilon$.
Let $u_\varepsilon(z)$ be its factor with all zeros in the lower (upper) half plane for
$P_1=P_{\min}$ ($P_{\max}$).
By (iii) in the proof of Theorem~\ref{thm:real}(a), the linear map $P\mapsto G(P)$ is
bijective on the space of Hermitian matrices. Hence there are unique Hermitian matrices
$P_\varepsilon$ with $G(P_\varepsilon)=G(P)+\varepsilon I$ and $P_{1,\varepsilon}$ whose
$G(P_{1,\varepsilon})$ is the rank-one matrix corresponding to $u_\varepsilon(z)$.
Both $G(P_\varepsilon)$ and $G(P_{1,\varepsilon})$ satisfy Eq.~\eqref{eq:gram} for
$\Pi_\varepsilon(\omega)$, so that $G(P_\varepsilon-P_{1,\varepsilon})\in\mathcal E$, and
(iii) and (iv) in the same proof give $(P_\varepsilon-P_{1,\varepsilon})\bm g=0$.
The argument above uses only $\Delta\bm g=0$, $Q(P)\geq0$, and
$Q(P_1)=\bm q\bm q^\dagger$, and therefore holds for $P_\varepsilon$ and $P_{1,\varepsilon}$.
As $\varepsilon\to0$, $P_\varepsilon\to P$, and $u_\varepsilon(z)$ tends to $u(z)$ up to a
phase, so that $P_{1,\varepsilon}\to P_1$.
Hence Eq.~\eqref{eq:extremal} holds in general. \qed

\section{Proofs for Sec.~\ref{sec:place}}
\label{app:tail}

\subsection{Proof of Theorem~\ref{thm:place}(a)}
\label{app:tailproof}

For any physical realization and sufficiently large $|\omega|$,
Eq.~\eqref{eq:imF} gives
$\im F(\omega)=\bigl\|\sum_{j\geq0}\Gamma^{1/2}K^j\bm g\,\omega^{-j-1}\bigr\|^2$.
Since $\im F(\omega)$ decays as $\omega^{-2(k+1)}$,
$k$ is the smallest non-negative integer $j$ satisfying $\Gamma^{1/2}K^j\bm g\neq0$,
and the leading coefficient is $\|\Gamma^{1/2}K^k\bm g\|^2$.

Since $\Gamma\geq0$, $\Gamma^{1/2}\bm x=0$ is equivalent to $\Gamma\bm x=0$.
Therefore, $k$ is also the smallest $j$ satisfying $\Gamma K^j\bm g\neq0$.
This implies that $K^{j+1}\bm g=(H-\ii\Gamma)K^j\bm g=HK^j\bm g$ for $j<k$,
and that $K^j\bm g=H^j\bm g$ for $j\leq k$ by induction.
Hence $k$ is the smallest non-negative integer $j$ satisfying $\Gamma H^j\bm g\neq0$,
which is the first statement of Theorem~\ref{thm:place}(a).
Moreover, since $K^k\bm g=H^k\bm g$, the leading coefficient can be written as $\|\Gamma^{1/2}K^k\bm g\|^2=\bm g^\dagger H^k\Gamma H^k\bm g$, which proves Eq.~\eqref{eq:tailcoef}.

We next prove the second statement.
In a minimal realization, the vectors $K^j\bm g$ ($j=0,\dots,n-1$) are linearly independent.
Hence so are $\bm g,H\bm g,\dots,H^k\bm g$, and the Lanczos algorithm runs for at least $k+1$ steps.
Since $\spn\{\bm\xi_1,\dots,\bm\xi_j\}=\spn\{\bm g,\dots,H^{j-1}\bm g\}$, the conditions
$\Gamma H^j\bm g=0$ ($j<k$) are equivalent to $\Gamma \bm\xi_j=0$ ($j\leq k$).
Moreover, $H^k\bm g$ has a nonzero component $c$ along $\bm\xi_{k+1}$, so that
$\Gamma H^k\bm g=c\,\Gamma\bm\xi_{k+1}$. By the first part,
$\Gamma H^k\bm g\neq 0$; hence $\Gamma\bm\xi_{k+1}\neq0$ and
$\bm\xi_{k+1}^\dagger\Gamma \bm\xi_{k+1}=\|\Gamma^{1/2}\bm\xi_{k+1}\|^2>0$. \qed

\subsection{Proof of Theorem~\ref{thm:place}(b)}

Let $\omega_0$ be a real zero of $\Pi(z)$, and take any minimal realization.
The eigenvalues of $K$ are the poles of the stable function $F(z)$, and none of them is
real. Hence $D(\omega_0)\neq0$, and $R(\omega_0)$ exists.
Since $\Pi(\omega_0)=0$, Eq.~\eqref{eq:Pi} gives
$\im F(\omega_0)=\Pi(\omega_0)/|D(\omega_0)|^2=0$.
On the other hand, Eq.~\eqref{eq:imF} at $z=\omega_0$ reads
$\im F(\omega_0)=\|\Gamma^{1/2}R(\omega_0)\bm g\|^2$.
Therefore $\Gamma^{1/2}R(\omega_0)\bm g=0$, and multiplying by $\Gamma^{1/2}$ from the
left gives Eq.~\eqref{eq:dark}. \qed

\subsection{Proof of Theorem~\ref{thm:place}(c)}
\label{app:positive}

We show (c1)$\Rightarrow$(c2)$\Rightarrow$(c3)$\Rightarrow$(c1).
First, (c1)$\Rightarrow$(c2) is obvious.

Next, we show (c2)$\Rightarrow$(c3). Consider a physical realization with $\Gamma>0$,
minimal or not. Then $K$ has no real eigenvalue, because $K\bm x=\omega\bm x$ with real
$\omega$ would give $\bm x^\dagger\Gamma\bm x=0$. Hence $R(\omega)$ exists for every real
$\omega$, and $R(\omega)\bm g\neq0$ because $R(\omega)$ is invertible and $\bm g\neq0$.
Since $\Gamma>0$, Eq.~\eqref{eq:imF} then gives
$\im F(\omega)=\|\Gamma^{1/2}R(\omega)\bm g\|^2>0$ for any real $\omega$.
Moreover, $\Gamma\bm g\neq0$, so that $k=0$ by
Theorem~\ref{thm:place}(a), and Eq.~\eqref{eq:tailcoef} gives
$\lim_{\omega\to\infty}\omega^2\im F(\omega)=\bm g^\dagger\Gamma\bm g>0$. This is (c3).

Finally, we show (c3)$\Rightarrow$(c1).
The idea is to start from a one-end-damped chain and to switch on small damping rates at the
other sites without changing $F(z)$.
Let $(K,\bm g)$ denote a chain with diagonal entries $\epsilon_j-\ii\gamma_j$
($j=1,\dots,n$) and couplings $t_j$ ($j=1,\dots,n-1$).
The starting point is the one-end-damped chain $(K_0,\bm g_0)$ of $F(z)$
(Sec.~\ref{sec:structure}), for which $\gamma_1>0$ and $\gamma_2=\dots=\gamma_n=0$.
We choose the one whose amplitude $u_0(z)$ has all its zeros in the lower half plane; under
(c3), $u_0(z)$ has degree $n-1$ and no real zeros.
In the following, we show that for sufficiently small $\gamma_2,\dots,\gamma_n>0$ the other parameters
$\epsilon_j$, $t_j$, $\gamma_1$, and $\bm g$ can be adjusted such that $(K,\bm g)$ is a
realization of the same $F(z)$.

For given values of $\gamma_2,\dots,\gamma_n$ we first determine
$\bm\vartheta=(\epsilon_1,\dots,\epsilon_n,t_1,\dots,t_{n-1},\gamma_1)$ such that
$\det(zI-K)=D(z)$.
The right-hand side is fixed by $F(z)$ because $D(z)$ is the same for all minimal realizations (Sec.~\ref{sec:channels}), whereas the left-hand side depends on $\bm\vartheta$;
comparing the coefficients gives $2n$ real equations for the $2n$ components of $\bm\vartheta$.
For $\gamma_2=\dots=\gamma_n=0$, the parameters $\bm\vartheta_0$ of $K_0$ solve these equations.
In this case, $\bm\vartheta$ can be computed explicitly from the coefficients of $\det(zI-K)$:
by Eq.~\eqref{eq:DH}, their real and imaginary parts give $\det(zI-H)$, $\gamma_1$, and
$\det(zI-H_{[2,n]})$, and the continued-fraction expansion of the ratio of the two
determinants gives $\epsilon_j$ and $t_j$.
The map from $\bm\vartheta$ to the coefficients thus has a smooth inverse near
$\bm\vartheta_0$, so that its Jacobian is invertible there.
The implicit function theorem therefore gives a solution
near $\bm\vartheta_0$ for small $\gamma_2,\dots,\gamma_n$.

For the chain $K$ obtained above, we next determine $\bm g$ such that its spectral polynomial
\begin{equation}
  \Pi_{\bm g}(\omega)=\sum_{j=1}^n\gamma_j\,
  \bigl|D(\omega)\,\bm e_j^\dagger R(\omega)\bm g\bigr|^2
\end{equation}
equals $\Pi(\omega)$. This gives $2n-1$ real equations for the $2n$ real parameters of
$\bm g$; the constant phase of $\bm g$ remains free because it does not affect
$\Pi_{\bm g}(\omega)$.
For $K=K_0$, $\bm g_0$ solves these equations.
We apply the implicit function theorem to the map from $(\gamma_2,\dots,\gamma_n,\bm g)$ to
the coefficients of $\Pi_{\bm g}(\omega)$: a solution near $\bm g_0$ exists for small
$\gamma_2,\dots,\gamma_n$ if the derivative of this map with respect to $\bm g$ is surjective
at $K=K_0$ and $\bm g=\bm g_0$.

To show this, we set $K=K_0$. Then $\Pi_{\bm g}(\omega)=|u(\omega)|^2$ with
$u(z)=\sqrt{\gamma_1}\sum_jg_j\,D(z)\,\bm e_1^\dagger R(z)\bm e_j$.
The polynomials $D(z)\,\bm e_1^\dagger R(z)\bm e_j$ ($j=1,\dots,n$) have degrees $n-j$
(Appendix~\ref{app:Piend}) and therefore form a basis of the polynomials of degree at most
$n-1$. Hence $\bm g\mapsto u(z)$ is a linear bijection onto this space, and we can use $u(z)$
instead of $\bm g$.
When $u(z)$ is changed from $u_0(z)$ to $u_0(z)+\delta u(z)$, the change of
$\Pi_{\bm g}(\omega)$ to first order is
$\delta\Pi(\omega)=u_0(\omega)^*\,\delta u(\omega)+u_0(\omega)\,\delta u(\omega)^*$.
The derivative is thus the linear map $\delta u(z)\mapsto\delta\Pi(\omega)$ from a space of
real dimension $2n$ to the real polynomials of degree at most $2n-2$, a space of
real dimension $2n-1$. It is surjective if its kernel has real dimension one.
To determine the kernel, let $\delta\Pi(\omega)=0$ for all $\omega$. Then
$u_0(z^*)^*\,\delta u(z)=-u_0(z)\,\delta u(z^*)^*$ for all $z$.
Since $u_0(z)$ and $u_0(z^*)^*$ have their zeros in opposite half planes, $u_0(z)$ divides
$\delta u(z)$. As $\deg\delta u\leq n-1=\deg u_0$, $\delta u(z)=a\,u_0(z)$ with a constant $a$,
and inserting this into the equation gives $a=-a^*$.
The solutions of $\delta\Pi(\omega)=0$ are therefore $\delta u(z)=\ii b\,u_0(z)$ with a real
parameter $b$. Hence the kernel is one-dimensional, and the derivative is surjective.
Therefore, for small $\gamma_2,\dots,\gamma_n$ there is a $\bm g$ near $\bm g_0$ with
$\Pi_{\bm g}(\omega)=\Pi(\omega)$.

By the above construction, $(K,\bm g)$ has the same $D(z)$ and $\Pi(\omega)$ as $(K_0,\bm g_0)$.
The resulting function $\tilde F(z)=\bm g^\dagger(K-zI)^{-1}\bm g$ therefore has
the same imaginary part as $F(z)$ on the real axis.
Thus $\Delta(z)=\tilde F(z)-F(z)$ satisfies $\Delta(z)=\Delta(z^*)^*$.
Since its poles can lie only in the open lower half plane, it has no poles.
As $\Delta(z)\to0$ for $z\to\infty$, it vanishes identically.
Hence $(K,\bm g)$ is a realization of $F(z)$.
For small positive $\gamma_2,\dots,\gamma_n$, $\gamma_1$ and the $t_j$ are close to their
values in $K_0$ and hence positive, so the realization has the form (c1). \qed

\section{Proofs for Sec.~\ref{sec:endchain}}
\label{app:jfrac}

\subsection{Derivation of Eq.~\eqref{eq:Piend}}
\label{app:Piend}

For an end-coupled chain, $\bm g=\sqrt\alpha\,\bm e_1$ and
$\Gamma=\diag(\gamma_1,\dots,\gamma_n)$, so that Eq.~\eqref{eq:imF} gives
$\Pi(\omega)=|D(\omega)|^2\,\im F(\omega)
=\alpha\sum_j\gamma_j\,|D(\omega)\,\bm e_j^\dagger R(\omega)\bm e_1|^2$.
The cofactors of the tridiagonal matrix $K-zI$
give $D(z)\,\bm e_j^\dagger R(z)\bm e_1=-\bigl(\prod_{i<j}t_i\bigr)\,d_{j+1}(z)$, and
Eq.~\eqref{eq:Piend} follows.

\subsection{Proof of Theorem~\ref{thm:endchain}(a)}

For the function $F(z)=-N(z)/D(z)$ of a minimal physical realization with $n$ modes, $D(z)$ is
a monic polynomial of degree $n$, and $N(z)$ is a polynomial of degree $n-1$ whose leading
coefficient $\|\bm g\|^2$ is real. Hence $F(z)$ is determined by $2n+(2n-1)=4n-1$ real
coefficients. The conditions that $F(z)$ is stable and that $\Pi(\omega)$ has no real zeros and
degree $2n-2$ are preserved under small changes of these coefficients, so for functions
satisfying these conditions, the $4n-1$ coefficients can be varied independently. End-coupled chains with
all $\gamma_j>0$ satisfy these conditions by Eq.~\eqref{eq:Piend}.

Apply the procedure~\eqref{eq:extract} to such an $F(z)$. As long as $\tau_j\neq0$, it runs
for $n$ steps and gives $F(z)=\alpha\,\bm e_1^\T(T-zI)^{-1}\bm e_1$ with the tridiagonal
matrix $T$ of Sec.~\ref{sec:endchain} and $\alpha=C(0)>0$.
The functions $F(z)$ with $\tau_j=0$ at some step can be excluded: they form a set of
dimension lower than $4n-1$, which contains no end-coupled chain, because $\tau_j=t_j^2>0$
for the latter.
The parameters $(\alpha;\sigma_1,\dots,\sigma_n;\tau_1,\dots,\tau_{n-1})$ are rational functions
of the $4n-1$ coefficients of $F(z)$, and conversely the coefficients of $F(z)$ are polynomials in
them. These parameters amount to $1+2n+2(n-1)=4n-1$ real numbers and can therefore be used as
independent parameters instead of the coefficients of $F(z)$.

The chain with the matrix $T$ is an end-coupled chain if and only if
\begin{equation}
  \im\tau_j=0,\quad \re\tau_j>0,\quad \im \sigma_j\leq 0 ,
  \label{eq:endclass}
\end{equation}
i.e., if it has couplings $t_j=\sqrt{\tau_j}>0$ and rates $\gamma_j=-\im\sigma_j\geq0$.
The $n-1$ equations $\im\tau_j=0$ ($j=1,\dots,n-1$) are independent,
and the inequalities do not reduce the dimension.
Hence end-coupled chains form a family of codimension $n-1$ and dimension $3n$,
parametrized by $\alpha$, $\epsilon_j$, $\gamma_j$, and $t_j$.
\qed

\subsection{Proof of Theorem~\ref{thm:endchain}(b)}

An end-coupled chain damped only at site $m$ is itself the chain seen by the system,
and $k=m-1$ follows from Theorem~\ref{thm:place}(a).
We therefore assume $k=m-1$ in the following.

We first rewrite the condition~\eqref{eq:singlesite}.
Take any minimal realization of $F(z)$ and choose the phases of the Lanczos vectors 
so that $t_j>0$ for $j<m$.
Let $x_j(z)=\bm\xi_j^\dagger R(z)\bm g$
in the basis of the chain seen by the system.
Since $\bm g=\sqrt\alpha\,\bm\xi_1$,
$F(z)=\sqrt\alpha\,x_1(z)$, i.e., $x_1(z)=\sqrt\alpha\,F_1(z)$.
By Theorem~\ref{thm:place}(a), the first $m-1$ Lanczos sites are lossless,
so that $\bm\xi_j^\dagger K=\bm\xi_j^\dagger H$ for $j<m$.
As $H$ is tridiagonal in this basis,
$\bm\xi_j^\dagger H=t_{j-1}\bm\xi_{j-1}^\dagger+\epsilon_j\bm\xi_j^\dagger+t_j\bm\xi_{j+1}^\dagger$
with $\epsilon_j=\bm\xi_j^\dagger H\bm\xi_j$ and $t_0=0$.
Multiplying $(K-zI)R(z)\bm g=\bm g$ by $\bm\xi_j^\dagger$ from the left therefore gives
$t_{j-1}x_{j-1}(z)+(\epsilon_j-z)\,x_j(z)+t_jx_{j+1}(z)=\sqrt\alpha\,\delta_{j1}$
for $j<m$.
Let $f_1(z)=F_1(z)$ and $f_{j+1}(z)=-x_{j+1}(z)/[t_jx_j(z)]$ for $j<m$. Division by $x_j(z)$,
together with $x_1(z)=\sqrt\alpha\,F_1(z)$ for $j=1$, gives
\begin{equation}
  \frac{1}{f_j(z)}=\epsilon_j-z-t_j^2f_{j+1}(z)\qquad(1\leq j<m).
\end{equation}
In the expansion $R(z)=-\sum_{l\geq0}K^l/z^{l+1}$, $K^l\bm g=H^l\bm g$ for $l\leq m-1$
(Appendix~\ref{app:tailproof}). As $H$ is tridiagonal, $\bm\xi_j^\dagger H^l\bm g=0$ for $l<j-1$ and
$\bm\xi_j^\dagger H^{j-1}\bm g=\sqrt\alpha\,t_1\cdots t_{j-1}$.
Hence, for $j\leq m$, the leading term of $x_j(z)$ for $z\to\infty$ is
$-\sqrt\alpha\,t_1\cdots t_{j-1}/z^j$, and $f_{j+1}(z)=-1/z+O(z^{-2})$ for $j<m$.
Therefore, $1/f_j(z)+z=\epsilon_j+t_j^2/z+O(z^{-2})$, which has the form of
Eq.~\eqref{eq:extract}. Starting from $f_1(z)=F_1(z)$, the first $m-1$ steps of the procedure
thus give $\sigma_j=\epsilon_j$, $t_j^2$, and $F_{j+1}(z)=f_{j+1}(z)$.
That is, $x_{j+1}(z)=-t_jF_{j+1}(z)\,x_j(z)$ for $j<m$,
and $x_m(z)$ is determined by $F(z)$ alone, independently of the realization.
Since the $\epsilon_j$ are real, Eq.~\eqref{eq:jfrac} gives
$\im F_j(\omega)=t_j^2|F_j(\omega)|^2\,\im F_{j+1}(\omega)$
as an identity of rational functions of $\omega$.
Iteration gives $|F_m(\omega)|^2\,\im F(\omega)=|x_m(\omega)|^2\,\im F_m(\omega)$.
Since neither $F_m(z)$ nor $x_m(z)$ vanishes identically,
Eq.~\eqref{eq:singlesite} is equivalent to $\im F(\omega)=\kappa\,|x_m(\omega)|^2$.

Next, we prove necessity.
Suppose that there is a physical realization by an end-coupled chain damped only at site $m$,
with rate $\gamma$. Then Eq.~\eqref{eq:imF} gives
$\im F(\omega)=\gamma\,|x_m(\omega)|^2$, so that Eq.~\eqref{eq:singlesite} holds with
$\kappa=\gamma$. The matrix $H_{[m+1,n]}$ in Eq.~\eqref{eq:Pisingle} is a real symmetric tridiagonal matrix
with nonzero couplings, so its $n-m$ eigenvalues are real and distinct. As its characteristic
polynomial enters Eq.~\eqref{eq:Pisingle} squared, each eigenvalue is a zero of $\Pi(z)$ of
multiplicity two, and there are no other finite zeros.
Hence $r=n-m$ and $d=n-1-k-r=0$, and the minimal realization is unique up to a unitary
transformation by Theorem~\ref{thm:real}(b).

Conversely, let Eq.~\eqref{eq:singlesite} hold. Then $u(z)=\sqrt\kappa\,D(z)\,x_m(z)$ is a polynomial of
degree at most $n-1$ with $\Pi(\omega)=|u(\omega)|^2$. By Theorem~\ref{thm:real}(c) there is a
single-jump realization corresponding to this factorization; with a suitable vector $\bm\chi$,
its dissipation matrix is $\Gamma=\kappa\,\bm\chi\bm\chi^\dagger$, and
$u(z)=\sqrt\kappa\,D(z)\,\bm\chi^\dagger R(z)\bm g$.
Let $\bm\xi_j$ now be the Lanczos vectors of this realization, i.e., the basis of the chain
seen by the system, again with phases chosen so that $t_j>0$ for $j<m$.
Since $x_m(z)$ is independent of the realization,
$x_m(z)=\bm\xi_m^\dagger R(z)\bm g$, and hence
$(\bm\chi-\bm\xi_m)^\dagger R(z)\bm g=0$ for all $z$. By Eq.~\eqref{eq:W} and the invertibility
of $W$, $\bm\chi=\bm\xi_m$, i.e., $\Gamma=\kappa\,\bm\xi_m\bm\xi_m^\dagger$.
Since $\bm\xi_m$ belongs to the Krylov space of $H$ generated by $\bm g$, this space is
invariant under $\Gamma$ and hence under $K$. By minimality, it is all of $\mathbb C^n$.
In the basis $\bm\xi_1,\dots,\bm\xi_n$, with phases chosen so that all $t_j>0$, this realization is
therefore an end-coupled chain that is damped only at site $m$. \qed

\bibliography{paper1_refs}

\end{document}